\documentclass[conference,a4paper]{IEEEtran}

\usepackage{amsmath}
\usepackage[T1]{fontenc}
\usepackage{newtxtext,newtxmath}
\usepackage{graphicx}
\usepackage{booktabs}
\usepackage{array}
\usepackage{microtype}
\usepackage{url}
\usepackage[numbers,sort]{natbib}
\usepackage{pgfplots,pgfplotstable}
\usepackage[hidelinks]{hyperref}
\usepackage{flushend}  

\ExplSyntaxOn
\cs_new_protected:Npn \ReadReferenceList #1
{
  \file_if_exist:nTF {#1}
  {
    \file_get:nnN {#1} {} \l_tmpa_tl
    \regex_replace_all:nnN
      {(\d) -{2,} ([a-z]?\d)}
      {\1 \c{nobreakspace} to \c{nobreakspace} \2}
      \l_tmpa_tl
    \regex_replace_all:nnN
      {-{2,} \c{blpage}}
      {\c{nobreakspace} to \c{nobreakspace} \c{blpage}}
      \l_tmpa_tl
    \tl_use:N \l_tmpa_tl
  }
  {\iow_term:x {No~file~#1.}}
}
\ExplSyntaxOff
\makeatletter
\let\PlainBibliography\bibliography
\renewcommand{\bibliography}[1]{%
  \begingroup
  \let\@input@\ReadReferenceList
  \PlainBibliography{#1}%
  \endgroup
}
\makeatother
\pgfplotsset{compat=1.18}
\usetikzlibrary{arrows.meta,calc,positioning,patterns}
\usepgfplotslibrary{groupplots,fillbetween}
\definecolor{okBlue}{HTML}{0072B2}
\definecolor{okOrange}{HTML}{E69F00}
\definecolor{okVermillion}{HTML}{D55E00}
\definecolor{okGreen}{HTML}{009E73}
\definecolor{okSky}{HTML}{56B4E9}
\definecolor{okPurple}{HTML}{CC79A7}
\definecolor{inkGrey}{HTML}{2B2B2B}
\definecolor{midGrey}{HTML}{888888}
\definecolor{gridGrey}{HTML}{E4E4E4}

\pgfplotsset{
  nc/axis/.style={
    scale only axis,
    font=\footnotesize,
    tick label style={font=\footnotesize},
    label style={font=\footnotesize},
    title style={font=\footnotesize\bfseries,anchor=south west,at={(0,1)},
      xshift=-2pt,yshift=2pt,align=left},
    legend style={font=\scriptsize,draw=none,fill=white,fill opacity=0.92,
      text opacity=1,cells={anchor=west},inner sep=1.5pt,row sep=-0.5pt},
    legend cell align=left,
    axis lines*=left,
    axis line style={inkGrey,line width=0.55pt},
    every tick/.style={inkGrey,line width=0.55pt},
    tick align=outside,
    major tick length=2.5pt,
    minor tick length=1.5pt,
    xmajorgrids,ymajorgrids,
    grid style={gridGrey,line width=0.4pt},
    every axis plot/.append style={line width=1.0pt,mark size=2.1pt,
      mark options={solid}},
    error bars/error bar style={line width=0.65pt,solid},
    error bars/error mark options={rotate=90,mark size=2pt,line width=0.65pt},
    scaled ticks=false,
    /pgf/number format/1000 sep={},
  },
  nc/logpct/.style={
    log basis x=10,
    xticklabel={\pgfmathparse{exp(\tick)}%
      \pgfmathprintnumber[fixed,precision=1]{\pgfmathresult}},
  },
}
\tikzset{
  nc/annot/.style={font=\scriptsize,text=inkGrey,inner sep=1pt},
}

\pgfplotstableread[row sep=\\]{
x y xerr yerr\\
55.2451 71.4515 1.4542 1.6184\\
}\matchedUnprotected
\pgfplotstableread[row sep=\\]{
x y xerr yerr\\
1.2769 64.8495 0.1264 2.2905\\
}\matchedRand
\pgfplotstableread[row sep=\\]{
x y xerr yerr\\
1.1672 62.1662 0.2205 3.2557\\
}\matchedEmin
\pgfplotstableread[row sep=\\]{
x y xerr yerr\\
1.1306 62.0675 0.1012 1.8005\\
}\matchedEmax
\pgfplotstableread[row sep=\\]{
x y xerr yerr\\
1.2159 71.4515 0.0576 1.6184\\
}\matchedClosure
\pgfplotstableread[row sep=\\]{
eps bca uia bound\\
0.0000 50.0000 1.1590 1.1590\\
0.5000 55.2539 1.1585 1.8966\\
1.0000 59.9131 1.1325 3.0890\\
1.5000 63.6249 1.1419 4.9928\\
2.0000 66.3374 1.1806 7.9735\\
2.5000 68.1970 1.2053 12.4996\\
3.0000 69.4168 1.2214 19.0626\\
4.0000 70.6799 1.2382 39.0325\\
6.0000 71.3454 1.2470 82.5498\\
}\ldpFrontier
\pgfplotstableread[row sep=\\]{
pos mean err\\
8.0000 19.3959 2.7774\\
7.0000 25.6833 3.3178\\
6.0000 29.5899 3.7709\\
5.0000 37.9909 5.0120\\
4.0000 34.9558 4.7089\\
3.0000 38.2747 5.0851\\
2.0000 5.2104 1.0223\\
1.0000 5.1519 0.7076\\
}\heldoutBars
\pgfplotstableread[row sep=\\]{
q mean low high bound prior\\
1.0000 5.2259 4.2452 6.2066 9.7988 4.8994\\
2.0000 5.3257 4.3900 6.2613 19.5977 4.8994\\
4.0000 5.5943 4.6366 6.5519 78.3906 4.8994\\
8.0000 5.8986 4.9214 6.8758 100.0000 4.8994\\
16.0000 6.2243 5.2785 7.1701 100.0000 4.8994\\
32.0000 6.5435 5.6286 7.4584 100.0000 4.8994\\
64.0000 6.9594 5.5509 8.3680 100.0000 4.8994\\
}\seqBinary
\pgfplotstableread[row sep=\\]{
q mean bound prior\\
1.0000 4.9800 16.0000 4.0000\\
2.0000 6.4700 64.0000 4.0000\\
4.0000 7.5900 100.0000 4.0000\\
8.0000 8.8600 100.0000 4.0000\\
16.0000 10.7000 100.0000 4.0000\\
32.0000 11.9500 100.0000 4.0000\\
64.0000 12.7200 100.0000 4.0000\\
}\seqFour
\pgfplotstableread[row sep=\\]{
delta none eps4 eps2 eps1\\
0.0000 6.9242 7.0007 6.6024 5.9782\\
0.1000 8.0429 7.9939 7.5070 6.7482\\
0.2000 10.0219 9.8004 9.3250 8.1791\\
0.3000 13.0089 12.7141 11.7935 9.7045\\
0.4000 15.6977 15.6899 14.5170 11.6067\\
}\skewStress
\pgfplotstableread[row sep=\\]{
snr exact measured ldpexact ldpmeasured\\
-10.0000 79.0687 79.0285 78.0231 78.0420\\
-7.5000 83.2513 83.2517 82.0552 82.0915\\
-5.0000 85.7096 85.7240 84.4250 84.4338\\
-2.5000 86.5071 86.5160 85.1938 85.1888\\
0.0000 86.6037 86.6031 85.2870 85.2850\\
}\chanAwgn
\pgfplotstableread[row sep=\\]{
snr exact measured ldpexact ldpmeasured\\
-10.0000 74.4040 74.3989 73.5262 73.5779\\
-7.5000 78.0514 78.0667 77.0423 77.0326\\
-5.0000 80.9900 81.0418 79.8752 79.8837\\
-2.5000 83.1106 83.0930 81.9195 81.9231\\
0.0000 84.5125 84.5673 83.2710 83.2561\\
}\chanBlock
\pgfplotstableread[row sep=\\]{
snr exact measured ldpexact ldpmeasured\\
-10.0000 78.7344 78.8152 77.7007 77.6259\\
-7.5000 82.8952 82.8677 81.7119 81.7095\\
-5.0000 85.4529 85.4622 84.1776 84.1811\\
-2.5000 86.4157 86.4017 85.1057 85.1039\\
0.0000 86.5932 86.5938 85.2769 85.2558\\
}\chanDiversity
\pgfplotstableread[row sep=\\]{
prob exact measured ldpexact ldpmeasured\\
0.0000 85.7096 85.7240 84.4250 84.4338\\
10.0000 85.3704 85.3790 84.0981 84.0835\\
30.0000 84.2613 84.2681 83.0289 83.0024\\
50.0000 82.1219 82.1383 80.9664 80.9686\\
}\eraseSymbol
\pgfplotstableread[row sep=\\]{
prob exact measured ldpexact ldpmeasured\\
0.0000 85.7096 85.7240 84.4250 84.4338\\
5.0000 83.9241 83.8987 82.7038 82.6921\\
10.0000 82.1386 82.1883 80.9825 80.9800\\
20.0000 78.5677 78.6017 77.5400 77.5648\\
}\erasePacket
\pgfplotstableread[row sep=\\]{
far q64\\
13.4932 6.8394\\
}\selPnHard
\pgfplotstableread[row sep=\\]{
far q64\\
11.7649 7.2908\\
9.8229 8.6841\\
7.9319 9.2071\\
6.6496 11.0625\\
5.4488 11.3472\\
4.2910 12.2400\\
}\selPnGlobal
\pgfplotstableread[row sep=\\]{
far q64\\
10.6860 6.7292\\
9.6434 6.3128\\
8.8847 6.6581\\
8.0961 6.0220\\
7.1481 7.2374\\
6.3932 7.3110\\
}\selPnOnline
\pgfplotstableread[row sep=\\]{
pos cmd abstain\\
1.0000 0.0266 0.0000\\
2.0000 0.0332 0.1371\\
3.0000 0.0303 0.0277\\
}\selKlDecomp
\pgfplotstableread[row sep=\\]{
far q64\\
27.8935 19.7778\\
}\selBciHard
\pgfplotstableread[row sep=\\]{
far q64\\
24.3056 30.3889\\
21.8750 33.8611\\
19.2130 34.5000\\
16.3966 35.5556\\
14.3519 37.4167\\
12.3843 42.6944\\
}\selBciGlobal
\pgfplotstableread[row sep=\\]{
far q64\\
25.1157 20.5556\\
22.5694 18.8056\\
20.1775 19.6389\\
17.8241 20.1111\\
15.7793 20.2500\\
13.4259 18.5000\\
}\selBciOnline
\pgfplotstableread[row sep=\\]{
idraw bca\\
1.8124 68.5805\\
}\codedSixteenHard
\pgfplotstableread[row sep=\\]{
idraw bca\\
2.7079 63.9138\\
}\codedSixteenPostEq
\pgfplotstableread[row sep=\\]{
idraw bca\\
2.4520 67.4860\\
2.3454 68.2573\\
}\codedSixteenPostUep
\pgfplotstableread[row sep=\\]{
idraw bca\\
3.1130 61.3721\\
3.5181 58.0164\\
}\codedSixteenFecPca
\pgfplotstableread[row sep=\\]{
idraw bca\\
4.1365 57.0181\\
7.8891 63.2438\\
10.2985 58.3219\\
}\codedSixteenUncoded
\pgfplotstableread[row sep=\\]{
idraw bca\\
2.4947 66.1817\\
}\codedSixteenMargin
\pgfplotstableread[row sep=\\]{
idraw bca\\
1.7697 69.0056\\
}\codedThirtyTwoHard
\pgfplotstableread[row sep=\\]{
idraw bca\\
3.2409 66.7485\\
}\codedThirtyTwoPostEq
\pgfplotstableread[row sep=\\]{
idraw bca\\
2.6866 68.8365\\
2.2814 68.8986\\
}\codedThirtyTwoPostUep
\pgfplotstableread[row sep=\\]{
idraw bca\\
5.2239 61.1226\\
5.1173 56.1483\\
}\codedThirtyTwoFecPca
\pgfplotstableread[row sep=\\]{
idraw bca\\
6.2687 59.7780\\
10.0213 65.6522\\
15.8422 61.4516\\
}\codedThirtyTwoUncoded
\pgfplotstableread[row sep=\\]{
idraw bca\\
2.6226 67.3232\\
}\codedThirtyTwoMargin
\pgfplotstableread[row sep=\\]{
pos val\\
2.0000 62.5502\\
3.0000 41.7168\\
4.0000 11.2693\\
}\auditBciOwn
\pgfplotstableread[row sep=\\]{
pos val err\\
1.0000 73.7809 2.5188\\
2.0000 66.4005 1.9438\\
3.0000 59.2168 3.2950\\
4.0000 53.5957 0.9106\\
}\auditBciFresh
\pgfplotstableread[row sep=\\]{
pos val\\
1.0000 19.0779\\
2.0000 19.2863\\
3.0000 20.6906\\
4.0000 14.6952\\
}\auditBciCmd
\pgfplotstableread[row sep=\\]{
pos val\\
2.0000 5.3536\\
3.0000 2.7288\\
4.0000 1.3501\\
}\auditPnOwn
\pgfplotstableread[row sep=\\]{
pos val err\\
1.0000 8.2109 0.7522\\
2.0000 9.2660 0.9732\\
3.0000 7.3202 1.6597\\
4.0000 6.2100 0.9210\\
}\auditPnFresh
\pgfplotstableread[row sep=\\]{
pos val\\
1.0000 1.3440\\
2.0000 1.2688\\
3.0000 1.0980\\
4.0000 1.0573\\
}\auditPnCmd
\pgfplotstableread[row sep=\\]{
eps command laplace logits pca full\\
1.0000 34.3364 27.3688 26.1829 25.0941 24.8272\\
2.0000 44.1597 30.3850 27.8619 25.9035 25.0864\\
4.0000 53.9460 36.2091 30.5139 27.3295 25.3943\\
8.0000 56.0610 43.9298 34.9005 30.0988 26.3966\\
}\certBci
\pgfplotstableread[row sep=\\]{
eps command laplace logits pca full\\
1.0000 59.4518 57.1877 51.9718 50.2923 50.0782\\
2.0000 65.5379 61.5651 53.4814 50.8142 50.4426\\
4.0000 69.8296 66.2526 56.4215 52.1978 51.4932\\
8.0000 70.5139 69.2864 60.7816 55.1141 53.7306\\
}\certPn
\pgfplotstableread[row sep=\\]{
sAbst sId mAbst mId\\
5.1193 56.3029 9.0141 52.8784\\
10.1031 56.2073 16.5039 49.9787\\
15.0714 56.1275 22.9292 46.9469\\
20.0405 55.4751 28.6528 43.6009\\
25.0399 54.2843 33.9706 39.9420\\
30.0262 54.5740 38.9064 37.0911\\
35.0306 53.3749 43.5559 34.7132\\
40.0190 53.0286 48.0513 32.8642\\
45.0053 51.7877 52.3768 31.0214\\
}\meqSdFrontier
\pgfplotstableread[row sep=\\]{
sAbst sId mAbst mId\\
20.0405 55.4751 28.6528 43.6009\\
}\meqSdPrimary
\pgfplotstableread[row sep=\\]{
abst id\\
0.0000 56.1183\\
}\meqSdHard
\pgfplotstableread[row sep=\\]{
sAbst sId mAbst mId\\
5.0648 30.5385 8.3017 28.4561\\
10.0492 30.0679 15.4230 27.2432\\
15.0263 30.3253 21.7080 25.5395\\
20.0326 30.6474 27.3788 23.7849\\
25.0275 30.1567 32.6366 22.2795\\
30.0123 30.2364 37.5733 21.5512\\
34.9998 30.0307 42.2759 20.9769\\
40.0010 29.8708 46.8015 19.8565\\
44.9976 30.0761 51.2039 18.6196\\
}\meqLsFrontier
\pgfplotstableread[row sep=\\]{
sAbst sId mAbst mId\\
20.0326 30.6474 27.3788 23.7849\\
}\meqLsPrimary
\pgfplotstableread[row sep=\\]{
abst id\\
0.0000 30.6974\\
}\meqLsHard
\pgfplotstableread[row sep=\\]{
pos diff minus plus\\
7.0000 -0.5228 1.5568 1.5568\\
6.0000 -8.4849 3.0267 3.0267\\
5.0000 -5.0350 3.1800 2.7650\\
4.0000 -4.1950 4.1300 3.6001\\
3.0000 -9.1389 12.1667 14.7785\\
}\meqForestOld
\pgfplotstableread[row sep=\\]{
pos diff minus plus\\
2.0000 -11.8743 5.3872 5.3872\\
1.0000 -6.8625 3.8374 3.8374\\
}\meqForestNew
\newcommand{\matchedAllRows}{%
Unprotected EEG & Raw EEG & $71.45\pm1.62$ & $55.25\pm1.45$ & reference &  & none \\
RAND & Perturbed EEG & $64.85\pm2.29$ & $1.28\pm0.13$ & 6.60 & 0.020 & none \\
EMIN & Perturbed EEG & $62.17\pm3.26$ & $1.17\pm0.22$ & 9.29 & 0.020 & none \\
EMAX & Perturbed EEG & $62.07\pm1.80$ & $1.13\pm0.10$ & 9.38 & $4.6\times10^{-4}$ & none \\
\midrule
Command only & 1-bit command & $71.45\pm1.62$ & $1.22\pm0.06$ & 0.00 & by constr. & 2.32 \\}

\newcommand{\selectiveRows}{%
PhysioNet $K=2$, AGTCNet & Hard command & 0.0 & 0.000 & 13.49 & 1.349 & 0.0000 & 5.33 & 6.84 [5.33, 8.34] \\
(103 subj., 5 groups) & Global abstain & 20.2 & 0.140 & 6.65 & 0.867 & 0.1371 & 6.56 & 11.06 [8.01, 14.11] \\
 & ARE gallery & 23.7 & 0.145 & 7.04 & 0.941 & 0.1227 & 5.61 & 5.17 [2.70, 7.64] \\
 & ARE online (ours) & 20.3 & 0.064 & 8.10 & 1.012 & 0.0277 & 5.36 & 6.02 [4.38, 7.66] \\
\midrule
PhysioNet $K=4$, EEGNet CV & Hard command & 0.0 & 0.000 & 51.82 & 5.182 & 0.0000 & 11.13 & 31.46 [25.96, 36.96] \\
(105 subj., 5 groups) & Global abstain & 21.1 & 0.243 & 37.56 & 3.967 & 0.3586 & 13.03 & 40.48 [28.94, 52.01] \\
 & ARE gallery & 22.5 & 0.105 & 36.77 & 3.902 & 0.0685 & 9.80 & 31.48 [22.71, 40.24] \\
 & ARE online (ours) & 20.2 & 0.024 & 38.41 & 4.043 & 0.0037 & 10.22 & 31.12 [23.36, 38.87] \\
\midrule
PhysioNet $K=4$, AGTCNet & Hard command & 0.0 & 0.000 & 43.85 & 4.385 & 0.0000 & 3.20 & 10.44 [4.90, 17.31] \\
(50 subj.) & Global abstain & 20.9 & 0.085 & 30.04 & 3.214 & 0.0430 & 2.92 & 12.54 [7.06, 19.15] \\
 & ARE online (ours) & 20.9 & 0.045 & 30.74 & 3.283 & 0.0115 & 3.23 & 10.48 [5.13, 17.15] \\
\midrule
PhysioNet $K=4$, EEGNet & Hard command & 0.0 & 0.000 & 45.50 & 4.550 & 0.0000 & 3.65 & 7.26 [3.77, 11.22] \\
(50 subj.) & Global abstain & 18.1 & 0.151 & 33.38 & 3.519 & 0.1562 & 4.01 & 16.90 [10.71, 23.70] \\
 & ARE online (ours) & 20.9 & 0.033 & 32.15 & 3.424 & 0.0062 & 3.69 & 7.69 [3.71, 12.55] \\
\midrule
BCI IV-2a $K=4$, AGTCNet & Hard command & 0.0 & 0.000 & 27.89 & 2.789 & 0.0000 & 11.46 & 19.78 [12.11, 27.39] \\
(9 LOSO subj.) & Global abstain & 21.6 & 0.089 & 16.40 & 1.856 & 0.0550 & 14.00 & 35.56 [22.39, 48.92] \\
 & ARE gallery & 20.4 & 0.048 & 17.48 & 1.952 & 0.0153 & 10.88 & 19.69 [11.72, 28.78] \\
 & ARE online (ours) & 20.1 & 0.007 & 17.82 & 1.984 & 0.0003 & 11.54 & 20.11 [12.58, 28.36] \\}
\newcommand{\selectivePairedRows}{%
PhysioNet $K=2$, AGTCNet & 5 groups & 0.137 & $+4.22$ [$+1.33$ to $+7.11$] & 0.015 & $-5.04$ [$-8.58$ to $-1.50$] & 0.017 & $+1.45$ [$+0.73$ to $+2.16$] \\
PhysioNet $K=4$, EEGNet CV & 5 groups & 0.359 & $+9.02$ [$+2.05$ to $+15.99$] & 0.023 & $-9.36$ [$-16.41$ to $-2.32$] & 0.021 & $+0.85$ [$+0.19$ to $+1.51$] \\
PhysioNet $K=4$, AGTCNet & 50 subj. & 0.043 & $+2.11$ [$-2.04$ to $+6.21$] & 0.34 & $-2.07$ [$-5.09$ to $+1.04$] & 0.21 & $+0.70$ [$-0.81$ to $+2.32$] \\
PhysioNet $K=4$, EEGNet & 50 subj. & 0.156 & $+9.64$ [$+4.84$ to $+15.13$] & $<0.001$ & $-9.21$ [$-14.82$ to $-4.31$] & $<0.001$ & $-1.23$ [$-3.83$ to $+1.45$] \\
BCI IV-2a $K=4$, AGTCNet & 9 subj. & 0.055 & $+15.78$ [$+1.61$ to $+31.56$] & 0.086 & $-15.44$ [$-30.64$ to $-2.58$] & 0.078 & $+1.43$ [$-0.85$ to $+3.78$] \\}
\newcommand{\bciTwoACleanRows}{%
Native 64-D EEGNet feature & 2,048 bits & 53.85 [52.95, 54.75] & 77.24 [74.28, 80.21] \\
4-D softmax posterior & 128 bits & 53.85 [52.95, 54.75] & 38.87 [37.36, 40.37] \\
2-bit command & 2 bits & 53.85 [52.95, 54.75] & 18.16 [17.13, 19.19] \\}

\newcommand{\testRows}{%
RAND minus unprotected BCA & seed & $-6.60$ & $-5.98$ & 0.004 & 0.020 \\
EMIN minus unprotected BCA & seed & $-9.29$ & $-5.82$ & 0.004 & 0.020 \\
EMAX minus unprotected BCA & seed & $-9.38$ & $-17.10$ & $6.9\times10^{-5}$ & $4.6\times10^{-4}$ \\
Strongest feature minus command attack & group & $+33.06$ & $17.26$ & $6.6\times10^{-5}$ & $4.6\times10^{-4}$ \\
Command attack minus prior floor & group & $+0.06$ & $0.33$ & 0.758 & 0.758 \\
UIA at $\epsilon=4$ minus prior floor & seed & $+0.08$ & $3.63$ & 0.022 & 0.066 \\
UIA at $\epsilon=4$ minus EMAX UIA & seed & $+0.11$ & $3.00$ & 0.040 & 0.079 \\}

\newcommand{\auditBciRows}{%
\multicolumn{5}{l}{\emph{As published~\cite{wang2025idremoval}, where identity is the accuracy of the network's own identifier}} \\
Unprotected EEGNet & 61.90 & 91.50 & n/r & n/r \\
ID-RemovalNet, EEGNet & 68.40 & 0.04 & n/r & n/r \\
ID-RemovalNet, ShallowCNN & 69.74 & 0.04 & n/r & n/r \\
ID-RemovalNet, DeepCNN & 65.12 & 0.12 & n/r & n/r \\
ID-RemovalNet, MDML & 72.45 & 0.25 & n/r & n/r \\
\midrule
\multicolumn{5}{l}{\emph{This work, same data and split, five seeds, 95\% intervals}} \\
Unprotected EEGNet & 56.11 [54.89, 57.34] & n/a & 73.78 [71.26, 76.30] & 19.08 [18.01, 20.15] \\
Adversarial censoring, $\lambda=0.03$ & 55.54 [53.44, 57.65] & 62.55 [60.03, 65.07] & 66.40 [64.46, 68.34] & 19.29 [18.63, 19.95] \\
Adversarial censoring, $\lambda=0.1$ & 44.07 [40.72, 47.41] & 41.72 [35.40, 48.03] & 59.22 [55.92, 62.51] & 20.69 [19.19, 22.19] \\
Adversarial censoring, $\lambda=0.3$ & 25.80 [25.42, 26.18] & 11.27 [8.13, 14.41] & 53.60 [52.69, 54.51] & 14.70 [12.10, 17.29] \\}
\newcommand{\auditPnRows}{%
Unprotected EEGNet & 70.53 [69.54, 71.52] & n/a & 8.21 [7.46, 8.96] & 1.34 [1.22, 1.47] \\
Adversarial censoring, $\lambda=0.01$ & 69.78 [68.33, 71.22] & 5.35 [4.01, 6.69] & 9.27 [8.29, 10.24] & 1.27 [1.14, 1.40] \\
Adversarial censoring, $\lambda=0.03$ & 63.44 [58.67, 68.22] & 2.73 [1.94, 3.52] & 7.32 [5.66, 8.98] & 1.10 [0.96, 1.24] \\
Adversarial censoring, $\lambda=0.1$ & 54.88 [49.55, 60.22] & 1.35 [1.12, 1.58] & 6.21 [5.29, 7.13] & 1.06 [0.93, 1.18] \\}
\newcommand{\certRows}{%
BCI IV-2a & Command, randomized response & $K$ symbols & $\epsilon$ & 34.34 & 44.16 & 53.95 & 56.06 & 56.11 \\
 & Decoder logits, Laplace noise$^{\mathrm{a}}$ & 4 & $\epsilon$ & 27.37 & 30.39 & 36.21 & 43.93 & 56.43 \\
 & Decoder logits, Gaussian noise & 4 & $(\epsilon, 10^{-5})$ & 26.18 & 27.86 & 30.51 & 34.90 & 56.44 \\
 & 16 principal components, Gaussian noise & 16 & $(\epsilon, 10^{-5})$ & 25.09 & 25.90 & 27.33 & 30.10 & 56.15 \\
 & Full feature, Gaussian noise & 248 & $(\epsilon, 10^{-5})$ & 24.83 & 25.09 & 25.39 & 26.40 & 54.16 \\
\midrule
PhysioNet & Command, randomized response & $K$ symbols & $\epsilon$ & 59.45 & 65.54 & 69.83 & 70.51 & 70.53 \\
 & Decoder logits, Laplace noise$^{\mathrm{a}}$ & 1 & $\epsilon$ & 57.19 & 61.57 & 66.25 & 69.29 & 70.52 \\
 & Decoder logits, Gaussian noise & 1 & $(\epsilon, 10^{-5})$ & 51.97 & 53.48 & 56.42 & 60.78 & 70.52 \\
 & 16 principal components, Gaussian noise & 16 & $(\epsilon, 10^{-5})$ & 50.29 & 50.81 & 52.20 & 55.11 & 71.25 \\
 & Full feature, Gaussian noise & 64 & $(\epsilon, 10^{-5})$ & 50.08 & 50.44 & 51.49 & 53.73 & 71.48 \\}
\newcommand{\parityRows}{%
\multicolumn{10}{l}{\emph{Settings on which the rule was first evaluated (predictions used before)}} \\
PhysioNet $K=2$, AGTCNet & 5 groups & 20.3 & 16.8 & 8.10 & 8.66 & 6.02 & 5.50 & $-0.52$ [$-2.08$ to $+1.03$] & 0.40 \\
PhysioNet $K=4$, EEGNet CV & 5 groups & 20.2 & 26.9 & 38.41 & 32.33 & 31.12 & 22.63 & $-8.48$ [$-11.51$ to $-5.46$] & 0.001 \\
PhysioNet $K=4$, AGTCNet & 50 subj. & 20.9 & 20.5 & 30.74 & 31.41 & 10.48 & 5.45 & $-5.04$ [$-8.21$ to $-2.27$] & $<0.001$ \\
PhysioNet $K=4$, EEGNet & 50 subj. & 20.9 & 21.3 & 32.15 & 31.69 & 7.69 & 3.49 & $-4.20$ [$-8.32$ to $-0.59$] & 0.033 \\
BCI IV-2a $K=4$, AGTCNet & 9 subj. & 20.1 & 20.4 & 17.82 & 16.98 & 20.11 & 10.97 & $-9.14$ [$-21.31$ to $+5.64$] & 0.25 \\
\midrule
\multicolumn{10}{l}{\emph{New corpus, protocol fixed in advance}} \\
Stieger $K=4$, same session & 5 groups & 20.0 & 28.7 & 40.89 & 34.39 & 55.48 & 43.60 & $-11.87$ [$-17.26$ to $-6.49$] & 0.004 \\
Stieger $K=4$, later session & 5 groups & 20.0 & 27.4 & 38.33 & 32.97 & 30.65 & 23.78 & $-6.86$ [$-10.70$ to $-3.03$] & 0.008 \\}
\newcommand{\parityAnalysisRows}{%
\multicolumn{6}{l}{\emph{MDE minus ARE}} \\
Identity over 64 commands (primary on the same session) & 5 groups & $-11.87$ [$-17.26$ to $-6.49$] & 0.004 & $-6.86$ [$-10.70$ to $-3.03$] & 0.008 \\
Identity over 64 commands at matched abstention & 5 groups & $-10.90$ [$-16.53$ to $-5.27$] & 0.006 & $-6.31$ [$-10.39$ to $-2.23$] & 0.013 \\
False-activation rate at matched abstention & 5 groups & $-1.07$ [$-1.59$ to $-0.54$] & 0.005 & $-0.80$ [$-1.46$ to $-0.15$] & 0.027 \\
Identity over 64 commands, attacker enrolled on the stream & 5 groups & $-19.19$ [$-24.54$ to $-13.83$] & $<0.001$ & $-21.09$ [$-26.03$ to $-16.16$] & $<0.001$ \\
False-activation rate & 5 groups & $-6.50$ [$-7.84$ to $-5.15$] & $<0.001$ & $-5.36$ [$-6.53$ to $-4.19$] & $<0.001$ \\
Abstention rate & 5 groups & $+8.61$ [$+7.10$ to $+10.13$] & $<0.001$ & $+7.35$ [$+6.23$ to $+8.46$] & $<0.001$ \\
Identity over 64 commands, per user & 62 users & $-11.89$ [$-15.58$ to $-8.36$] & $<0.001$ & $-6.88$ [$-10.58$ to $-3.31$] & $<0.001$ \\
Identity over 16 ordered commands, Markov attacker & 5 groups & $-9.25$ [$-12.65$ to $-5.86$] & 0.002 & $-5.29$ [$-8.13$ to $-2.46$] & 0.007 \\
\midrule
\multicolumn{6}{l}{\emph{Other comparisons, identity over 64 commands}} \\
MDE minus hard command & 5 groups & $-12.52$ [$-17.15$ to $-7.89$] & 0.002 & $-6.91$ [$-10.60$ to $-3.23$] & 0.006 \\
MDE minus global threshold & 5 groups & $-14.44$ [$-19.98$ to $-8.89$] & 0.002 & $-9.46$ [$-15.43$ to $-3.50$] & 0.012 \\
ARE minus global threshold & 5 groups & $-2.56$ [$-3.67$ to $-1.45$] & 0.003 & $-2.60$ [$-5.18$ to $-0.02$] & 0.049 \\}
\newcommand{\streamRows}{%
PhysioNet $K=2$, AGTCNet & 5 groups & 4.90 & 4.52 & 5.33 & 6.19 & 6.84 [5.33, 8.34] \\
PhysioNet $K=4$, EEGNet CV & 5 groups & 4.76 & 4.93 & 11.13 & 25.29 & 31.46 [25.96, 36.96] \\
PhysioNet $K=4$, AGTCNet & 50 subj. & 2.00 & 2.36 & 3.20 & 7.90 & 10.44 [4.90, 17.31] \\
PhysioNet $K=4$, EEGNet & 50 subj. & 2.00 & 2.36 & 3.65 & 5.62 & 7.26 [3.77, 11.22] \\
BCI IV-2a $K=4$, AGTCNet & 9 subj. & 11.11 & 11.11 & 11.46 & 16.64 & 19.78 [12.11, 27.39] \\
\midrule
Stieger $K=4$, same session & 5 groups & 8.08 & 8.33 & 17.87 & 43.36 & 56.12 [50.78, 61.46] \\
Stieger $K=4$, later session & 5 groups & 8.08 & 8.04 & 11.95 & 25.00 & 30.70 [25.37, 36.03] \\}
\newcommand{\selPnBinGhDiff}{$+4.22$}

\newcommand{\selPnBinGhPrel}{$p=0.015$}

\newcommand{\selPnBinOgCi}{$-8.58$ to $-1.50$}

\newcommand{\selPnBinOgPrel}{$p=0.017$}
\newcommand{\selPnBinFarOgDiff}{$+1.45$}
\newcommand{\selPnBinFarOgCi}{$+0.73$ to $+2.16$}

\newcommand{\selPnBinFarOgPrel}{$p=0.005$}
\newcommand{\selPnBinFarHard}{13.49\%}
\newcommand{\selPnBinFarGlob}{6.65\%}
\newcommand{\selPnBinFarOnl}{8.10\%}

\newcommand{\selFcCvGhDiff}{$+9.02$}

\newcommand{\selFcCvGhPrel}{$p=0.023$}

\newcommand{\selFcCvOgCi}{$-16.41$ to $-2.32$}

\newcommand{\selFcCvOgPrel}{$p=0.021$}

\newcommand{\selFcCvFarOgDiff}{$+0.85$}

\newcommand{\selFcCvFarOgPrel}{$p=0.023$}
\newcommand{\selFcCvFarHard}{51.82\%}
\newcommand{\selFcCvFarGlob}{37.56\%}
\newcommand{\selFcCvFarOnl}{38.41\%}

\newcommand{\selFcAGhDiff}{$+2.11$}

\newcommand{\selFcAGhPrel}{$p=0.34$}
\newcommand{\selFcAOgDiff}{$-2.07$}

\newcommand{\selFcAOgPrel}{$p=0.21$}

\newcommand{\selFcAFarHard}{43.85\%}
\newcommand{\selFcAFarGlob}{30.04\%}

\newcommand{\selFcAKlGlob}{0.0430}

\newcommand{\selFcEGhDiff}{$+9.64$}

\newcommand{\selFcEGhPrel}{$p<0.001$}

\newcommand{\selFcEOgCi}{$-14.82$ to $-4.31$}

\newcommand{\selFcEOgPrel}{$p<0.001$}

\newcommand{\selFcEFarHard}{45.50\%}
\newcommand{\selFcEFarGlob}{33.38\%}

\newcommand{\selFcEKlGlob}{0.1562}

\newcommand{\selBciGhDiff}{$+15.78$}

\newcommand{\selBciGhPrel}{$p=0.086$}

\newcommand{\selBciOgCi}{$-30.64$ to $-2.58$}

\newcommand{\selBciOgPrel}{$p=0.078$}

\newcommand{\selBciFarHard}{27.89\%}
\newcommand{\selBciFarGlob}{16.40\%}

\newcommand{\selFarCutMin}{27\%}
\newcommand{\selFarCutMax}{51\%}
\newcommand{\selKlCutMin}{3.7}
\newcommand{\selKlCutMax}{176}
\newcommand{\selBciFarDown}{9}
\newcommand{\selBciFarPrel}{$p=0.004$}
\newcommand{\selBciOgDown}{6}
\newcommand{\selFcEPmax}{0.014}

\newcommand{\selFcCvIdHard}{31.46\%}

\newcommand{\selFcCvAcc}{48.91\%}
\newcommand{\selFcCvPmax}{0.029}

\newcommand{\selFcCvSubjDown}{73}
\newcommand{\audBciUnBca}{56.11\%}

\newcommand{\audBciAdvALam}{0.03}
\newcommand{\audBciAdvABca}{55.54\%}
\newcommand{\audBciAdvAFresh}{66.40\%}

\newcommand{\audBciAdvAOwn}{62.55\%}

\newcommand{\audBciAdvCLam}{0.3}
\newcommand{\audBciAdvCBca}{25.80\%}
\newcommand{\audBciAdvCFresh}{53.60\%}

\newcommand{\audBciAdvCOwn}{11.27\%}
\newcommand{\pubIdrBca}{68.40\%}
\newcommand{\pubIdrRawBca}{61.90\%}
\newcommand{\pubIdrBestBca}{72.45\%}
\newcommand{\pubIdrUiaMin}{0.04\%}
\newcommand{\pubIdrUiaMax}{0.25\%}
\newcommand{\pubIdrUiaMaxAll}{2.08\%}
\newcommand{\pubIdrChanceMin}{6.25\%}
\newcommand{\pubIdrPairs}{16}
\newcommand{\audBciCmdMin}{14.70\%}
\newcommand{\audBciCmdMax}{20.69\%}
\newcommand{\audBciChance}{11.11\%}
\newcommand{\audBciTicks}{{Unprot.},{Adv.\\$\lambda{=}0.03$},{Adv.\\$\lambda{=}0.1$},{Adv.\\$\lambda{=}0.3$}}
\newcommand{\audBciCount}{4}
\newcommand{\audBciXmax}{4.6}
\newcommand{\audPnUnBca}{70.53\%}
\newcommand{\audPnUnFresh}{8.21\%}

\newcommand{\audPnAdvCBca}{54.88\%}
\newcommand{\audPnAdvCFresh}{6.21\%}

\newcommand{\audPnCmdMin}{1.06\%}
\newcommand{\audPnCmdMax}{1.34\%}
\newcommand{\audPnChance}{0.92\%}

\newcommand{\certBciChance}{25.0}
\newcommand{\certBciLapGapMin}{6.97}
\newcommand{\certBciLapGapMax}{17.74}

\newcommand{\certBciCmdFour}{53.95\%}

\newcommand{\certBciLogitFour}{30.51\%}

\newcommand{\certBciFullFour}{25.39\%}

\newcommand{\certPnChance}{50.0}
\newcommand{\certPnLapGapMin}{1.23}
\newcommand{\certPnLapGapMax}{3.97}

\newcommand{\certPnCmdFour}{69.83\%}

\newcommand{\certPnLogitFour}{56.42\%}

\newcommand{\certPnFullFour}{51.49\%}

\newcommand{\certLapGapP}{$p<0.001$}

\newcommand{\meqPnBinPrel}{$p=0.40$}
\newcommand{\meqFcCvIdScalar}{31.12\%}
\newcommand{\meqFcCvIdMeq}{22.63\%}

\newcommand{\meqFcCvPrel}{$p=0.001$}
\newcommand{\meqFcAIdScalar}{10.48\%}
\newcommand{\meqFcAIdMeq}{5.45\%}

\newcommand{\meqFcAPrel}{$p<0.001$}
\newcommand{\meqFcEIdScalar}{7.69\%}
\newcommand{\meqFcEIdMeq}{3.49\%}

\newcommand{\meqFcEPrel}{$p=0.033$}
\newcommand{\meqBciIdScalar}{20.11\%}
\newcommand{\meqBciIdMeq}{10.97\%}

\newcommand{\meqBciPrel}{$p=0.25$}
\newcommand{\meqForestTicks}{{Stieger, later session},{Stieger, same session},{BCI IV-2a $K{=}4$},{PhysioNet $K{=}4$, EEGNet},{PhysioNet $K{=}4$, AGTCNet},{PhysioNet $K{=}4$, CV},{PhysioNet $K{=}2$}}
\newcommand{\meqChance}{8.1\%}
\newcommand{\meqChancePlot}{8.08}
\newcommand{\meqAcc}{47.43\%}

\newcommand{\meqTrials}{55{,}799}
\newcommand{\meqShortShare}{12.6\%}
\newcommand{\meqShortMin}{1.6\%}
\newcommand{\meqShortMax}{38.4\%}
\newcommand{\meqGapMedian}{71}
\newcommand{\meqGapMin}{53}
\newcommand{\meqGapMax}{102}
\newcommand{\meqSdIdScalar}{55.48\%}
\newcommand{\meqSdFarScalar}{40.89\%}
\newcommand{\meqSdIdMeq}{43.60\%}
\newcommand{\meqSdFarMeq}{34.39\%}
\newcommand{\meqSdIdHard}{56.12\%}

\newcommand{\meqSdDiff}{11.87}
\newcommand{\meqSdCi}{$-17.26$ to $-6.49$}
\newcommand{\meqSdPrel}{$p=0.004$}
\newcommand{\meqSdSubjDown}{50}
\newcommand{\meqSdSubjPrel}{$p<0.001$}

\newcommand{\meqSdFarPrel}{$p<0.001$}
\newcommand{\meqSdAbstMeq}{28.7\%}
\newcommand{\meqSdAbstStdMeq}{0.050}
\newcommand{\meqSdAbstStdScalar}{0.005}
\newcommand{\meqSdDeficient}{97\%}
\newcommand{\meqSdKlCmdScalar}{0.552}
\newcommand{\meqSdKlCmdMeq}{0.243}

\newcommand{\meqSdMatchScalar}{54.50\%}

\newcommand{\meqSdMatchPrel}{$p=0.006$}
\newcommand{\meqSdMatchFarScalar}{35.46\%}
\newcommand{\meqSdMatchFarPrel}{$p=0.005$}
\newcommand{\meqSdStreamScalar}{65.21\%}
\newcommand{\meqSdStreamMeq}{46.03\%}

\newcommand{\meqSdStreamPrel}{$p<0.001$}
\newcommand{\meqSdScalarLo}{51.79\%}
\newcommand{\meqSdScalarHi}{56.30\%}
\newcommand{\meqSdMeqLo}{31.02\%}
\newcommand{\meqSdMeqHi}{52.88\%}
\newcommand{\meqSdSgDiff}{2.56}
\newcommand{\meqSdSgPrel}{$p=0.003$}
\newcommand{\meqSdOrdUni}{29.28\%}
\newcommand{\meqSdOrdMarkov}{26.85\%}
\newcommand{\meqLsIdScalar}{30.65\%}
\newcommand{\meqLsFarScalar}{38.33\%}
\newcommand{\meqLsIdMeq}{23.78\%}
\newcommand{\meqLsFarMeq}{32.97\%}

\newcommand{\meqLsDiff}{6.86}
\newcommand{\meqLsCi}{$-10.70$ to $-3.03$}
\newcommand{\meqLsPrel}{$p=0.008$}

\newcommand{\meqLsFarPrel}{$p<0.001$}
\newcommand{\meqLsAbstMeq}{27.4\%}

\newcommand{\pstPnBinChance}{4.90\%}
\newcommand{\pstPnBinCmd}{6.84\%}

\newcommand{\pstFcCvChance}{4.76\%}
\newcommand{\pstFcCvCmd}{31.46\%}

\newcommand{\pstBciChance}{11.11\%}
\newcommand{\pstBciCmd}{19.78\%}

\newcommand{\pstSdCmd}{56.12\%}

\newcommand{\pstSdCue}{8.33\%}

\newcommand{\pstLsCmd}{30.70\%}

\newcommand{\pstLsCue}{8.04\%}
\newcommand{\pstFourMin}{7.26\%}
\newcommand{\pstFourMax}{56.12\%}
\newcommand{\pstSdOkScalar}{39.07\%}
\newcommand{\pstSdOkMeq}{36.96\%}

\newcommand{\pstSdOkPrel}{$p<0.001$}

\newcommand{\pstSdLowAcc}{34.7\%}

\newcommand{\pstSdLowScalar}{70.5\%}
\newcommand{\pstSdLowMeq}{63.1\%}
\newcommand{\pstSdLowPrel}{$p=0.003$}

\newcommand{\pstSdHighAcc}{57.9\%}
\newcommand{\pstSdHighHard}{46.0\%}
\newcommand{\pstSdHighScalar}{44.0\%}
\newcommand{\pstSdHighMeq}{28.6\%}
\newcommand{\pstSdHighPrel}{$p<0.001$}
\newcommand{\pstSdRhoGain}{{-}0.24}
\newcommand{\pstSdRhoGainPrel}{$p=0.057$}
\newcommand{\pstLsOkScalar}{41.64\%}
\newcommand{\pstLsOkMeq}{39.65\%}

\newcommand{\pstLsOkPrel}{$p<0.001$}

\newcommand{\pstLsLowScalar}{28.2\%}
\newcommand{\pstLsLowMeq}{23.8\%}
\newcommand{\pstLsLowPrel}{$p=0.13$}

\newcommand{\pstLsHighAcc}{61.7\%}
\newcommand{\pstLsHighHard}{35.0\%}
\newcommand{\pstLsHighScalar}{34.9\%}
\newcommand{\pstLsHighMeq}{24.7\%}
\newcommand{\pstLsHighPrel}{$p=0.015$}
\newcommand{\pstLsRhoGain}{{-}0.10}
\newcommand{\pstLsRhoGainPrel}{$p=0.45$}

\newcommand{\PaperTitle}{Identity Leakage in EEG-BCI Command Streams and Causal On-Device Equalization}
\hypersetup{pdftitle={\PaperTitle},pdfauthor={Dinanath Padhya}}

\newtheorem{proposition}{Proposition}
\newtheorem{corollary}{Corollary}

\newcommand{\Pg}{P_{\mathrm{guess}}}
\newcommand{\pmax}{p_{\max}}
\newcommand{\Mset}{\mathcal{M}}
\newcommand{\RR}{\mathcal{R}_{\epsilon}}
\newcommand{\DKL}{D_{\mathrm{KL}}}
\newcommand{\Bern}{\mathrm{Bern}}

\makeatletter
\renewcommand{\abstract}{\normalfont\@IEEEabskeysecsize\bfseries\boldmath\textit{\abstractname}:\hspace{0.67em}\relax
  \@IEEEgobbleleadPARNLSP}
\renewcommand{\IEEEkeywords}{\normalfont\@IEEEabskeysecsize\bfseries\textit{\IEEEkeywordsname}:\hspace{0.67em}\relax
  \@IEEEgobbleleadPARNLSP}
\makeatother

\begin{document}
\bstctlcite{bstctl:names}
\title{Identity Leakage in EEG-BCI Command Streams\\ and Causal On-Device Equalization}
\author{\IEEEauthorblockN{Dinanath Padhya}
\IEEEauthorblockA{Department of Electronics and Computer Engineering\\
Thapathali Campus, Institute of Engineering\\
Tribhuvan University\\
Kathmandu, Nepal\\
dinanath@tcioe.edu.np}}
\maketitle

\begin{abstract}
Wearable electroencephalography (EEG) brain-computer interfaces (BCIs) that stream raw signals or learned features expose the wearer's biometric identity. When an actuator requires only discrete commands, on-device decoding can restrict transmission to a finite command or abstention symbol. This paper quantifies the identity leakage remaining in such command streams and introduces causal on-device rules to reduce it. Across three held-out motor-imagery datasets, command-only release preserves decoding accuracy while sharply reducing single-trial user identification (from $38.27\%$ to $5.21\%$ on 103 unseen subjects), and composes monotonically with any feature-level privacy defense. Across repeated trials, however, command streams accumulate identity: on a 62-subject dataset, 64 commands still identify \meqSdIdHard{} of wearers (\meqChance{} chance), whereas true-cue streams remain at chance, isolating subject-specific decoder error as the source. Adding confidence-based abstention improves actuator safety, but a global threshold leaks identity through user-specific abstention rates, which we isolate via an exact Kullback-Leibler decomposition. We introduce two causal on-device rules requiring no labels, retraining, or side information: \emph{Abstention-Rate Equalization (ARE)}, which adapts one threshold per device, and \emph{Message-Distribution Equalization (MDE)}, which adapts one threshold per command to reach the closest feasible release distribution to a public target. In a pre-specified evaluation on the unseen 62-subject dataset, MDE lowers 64-command identification relative to ARE from \meqSdIdScalar{} to \meqSdIdMeq{} within the same session and from \meqLsIdScalar{} to \meqLsIdMeq{} across sessions separated by a median of \meqGapMedian{} days, while further reducing false activations at the cost of higher abstention.
\end{abstract}


\section{Introduction}
\label{sec:intro}

A wearable brain-computer interface (BCI) separates neural signal acquisition from remote actuation across a wireless link \cite{wolpaw2002bci,casson2019wearable}. Most designs place that transmission boundary before decoding and send raw electroencephalography (EEG) recordings, compressed waveforms \cite{valenti2020rosneuro,fujihashi2024graph,pham2026near}, or learned neural representations \cite{ouyang2024neurobci,strypsteen2023distributed}. Streaming a rich signal is warranted when a remote host must inspect waveforms clinically, fuse multiple sensing modalities, or support tasks defined after deployment. It also exposes the wearer: EEG carries stable biometric traits \cite{marcel2007person,campisi2014brain,meng2023identity}, enabling any recipient of the stream to identify the user and link sessions across days.

Existing EEG privacy defenses typically keep a waveform or feature representation on the link and attempt to scrub identity cues through perturbations \cite{meng2023identity,meng2024multi,chen2025userwise} or identity-removal networks \cite{wang2025idremoval}. Stadler et al.~\cite{stadler2024least} proved that high-utility representations cannot in general suppress all information beyond the task label, and identity-removal networks are frequently evaluated only against an internal adversary trained alongside the encoder, which need not match an attacker trained afterwards on the released features~\cite{elazar2018adversarial}. Many practical BCIs, however, drive a fixed command vocabulary such as steering a wheelchair, moving a cursor, or selecting discrete targets. For such endpoints, compact convolutional decoders fit inside a trusted local transmitter with sub-3 ms single-thread latency, allowing the device to complete decoding locally and transmit only the command \cite{bonaci2015app,gunduz2023beyond}.

What has not been systematically examined is the biometric leakage of the command stream itself. A decoded command is produced from the wearer's EEG by a classifier that errs differently across individuals, so a sequence of commands can identify the wearer even when all users intend every command equally often. Practical actuators introduce a second channel. Because non-invasive EEG decoding remains error-prone, an explicit \emph{abstain} symbol lets the actuator remain idle on low-confidence trials and cuts false activations. Since EEG signal quality varies substantially across wearers, a single global confidence threshold makes some users abstain far more frequently than others, turning the abstention rate into an identity side channel.

This paper quantifies both stream-level leakage routes and introduces causal on-device thresholding rules to mitigate them. We study \emph{finite-command release}, which completes decoding inside a trusted wearable transmitter and releases a finite symbol representing either a command or abstention. Because the alphabet is finite, a single release satisfies an explicit prior-aware bound on Bayes identity guessing, optionally tightened with per-command local differential privacy (LDP). Over a multi-trial stream, single-release bounds saturate within a few commands, so stream leakage must be audited empirically across unseen subjects. We do not present local classification, quantitative information flow (QIF) cardinality bounds, or randomized response as new primitives; they are established tools applied here to establish a rigorous baseline. Our methodological contributions target stream-level leakage. An exact Kullback-Leibler (KL) chain-rule decomposition separates the pairwise identity divergence of a selective stream into an abstention-rate term and an acted-command distribution term, and one causal on-device rule addresses each. \emph{Abstention-Rate Equalization (ARE)} maintains a single adaptive threshold per device to equalize abstention rates across users. \emph{Message-Distribution Equalization (MDE)} maintains one adaptive threshold per command to steer every device toward a common public message distribution; we prove that its stationary release is the unique information-projection optimum reachable by abstention alone, and confirm its effect on an unseen 62-subject corpus under a pre-specified protocol. Neither rule requires server labels, decoder retraining, or transmitted side information.

The main contributions of this paper are as follows.
\begin{itemize}
\item Across three held-out EEG datasets, we show that finite-command release preserves decoding accuracy and cuts single-trial identification, yet 64-command streams still identify wearers through subject-specific decoder errors even with balanced cues.
\item We prove an exact KL decomposition of selective-release leakage (Proposition~\ref{prop:kl-decomp}) and introduce Abstention-Rate Equalization (ARE) to eliminate the abstention side channel causally without labels or retraining.
\item We introduce Message-Distribution Equalization (MDE), prove its optimality under abstention alone (Proposition~\ref{prop:thinning}), and confirm same-session and cross-session gains on an unseen 62-subject dataset.
\item We prove monotonic composition with any feature-level defense (Corollary~\ref{cor:compose}), show that fresh attackers break adversarially censored features while randomized commands beat certified noisy features, and verify sub-3 ms local EEGNet latency.
\end{itemize}

Throughout, comparisons between command-only release and methods that retain EEG waveforms or continuous features are treated as comparisons between distinct receiver capabilities (Table~\ref{tab:capability}), rather than rankings of interchangeable mechanisms.

\section{Related work}
\label{sec:related}

\subsection{EEG transmission and on-device decoding}
Wireless EEG transmission typically targets waveform reconstruction for storage or clinical inspection using autoencoders, graph transforms, or hybrid compression \cite{valenti2020rosneuro,fujihashi2024graph,pham2026near}. Distributed and semantic BCI designs send learned neural features to a remote host or fuse local decisions with compressed waveforms \cite{ouyang2024neurobci,strypsteen2023distributed,strypsteen2023source,huang2026semanticnn}, and task-oriented communication surveys identify transmitting the inferred class decision as the edge-compute limiting case \cite{gunduz2023beyond}. Compact convolutional architectures such as EEGNet and its quantized variants fit comfortably on low-power edge hardware \cite{lawhern2018eegnet,schneider2020qeegnet}. Our work focuses on this local-decoding regime, auditing both the privacy gain and the residual stream-level exposure when inference stops inside the wearable transmitter.

\subsection{EEG biometric privacy and least-privilege limits}
Because EEG reliably identifies individuals across sessions \cite{marcel2007person,campisi2014brain,yuste2017four,ienca2018brain,lopezbernal2021security}, Bonaci et al.~\cite{bonaci2015app} proposed a conceptual BCI anonymizer restricting disclosures to intended commands. Subsequent technical defenses modify EEG signals or learned features through sample-wise and user-wise perturbations \cite{meng2023identity,chen2025userwise}, multi-attribute perturbations \cite{meng2024multi}, representation-level identity removal such as ID-RemovalNet \cite{wang2025idremoval} and adversarial censoring \cite{ozdenizci2020invariant}, federated learning \cite{jia2024fedbs}, private transfer learning \cite{chen2026pat}, encoded-space inference \cite{khanam2026dsnet}, or differentially private generation \cite{paul2025generation,paul2026qdpg}. Stadler et al.~\cite{stadler2024least} established formal limits showing that least-privilege representations retaining high task utility cannot generally eliminate sensitive attributes, and work in text representation learning has shown that an internal adversary trained alongside an encoder can sit at chance while a freshly trained classifier still recovers the sensitive attribute~\cite{elazar2018adversarial}. Because predicted commands can differ from true cues in user-specific ways, command streams remain subject to these limits and require explicit empirical auditing.

\subsection{Information flow, local privacy, and selective abstention}
Bayes vulnerability measures an optimal observer's posterior guessing probability under an explicit prior \cite{smith2009qif,alvim2012gain,alvim2020science}, and generalized randomized response supplies pure $\epsilon$-LDP \cite{warner1965randomized,dwork2006calibrating,kasiviswanathan2011learn}. Our single-release certificates apply these results to a finite BCI output alphabet. Classification with a reject option trades coverage for actuator safety \cite{chow1970optimum}, and abstention can widen disparities across groups \cite{jones2021selective}. Prior post-processing equalizes predictions and rejections across a small number of known groups using pooled data \cite{schreuder2021classification}, while information-theoretic watchdog mechanisms filter samples using population joint densities \cite{hsu2019watchdogs} and class-adaptive thresholding in semi-supervised learning adjusts pseudo-label acceptance rates \cite{zhang2021flexmatch}. In a wearable BCI, every user forms a distinct group of one, no transmitter observes another wearer's signals, and the objective is to suppress any distributional signature that reveals identity to a stream observer. We are not aware of prior work auditing user identification from decoded BCI command streams or treating confidence abstention as an identity side channel. Our methodological additions are the KL decomposition, ARE, and MDE, whose stationary release is an information projection \cite{csiszar1975divergence} onto a public target.

\section{Method}
\label{sec:methods}

Our design rests on two simple building blocks inside a trusted local transmitter: a finite command release with explicit single-release accounting, and a local selective gate whose thresholds are equalized on the device, so that safety abstention and the released commands tell an observer as little as possible about who is wearing it.

\subsection{Threat model}
\label{sec:threat}

The transmitter, from electrode acquisition to the release rule, is trusted. The adversary is any party that observes the released stream and wants to learn who is wearing the device. We consider two such observers. The first is the remote endpoint or software running on it: it must receive the command in order to act, so encrypting the link cannot hide the message from it. The second is a passive eavesdropper on the radio link, who sees a channel output when the link is unencrypted or its key is compromised. Each observes a randomized function of the released message, so the bounds below apply to both. Link encryption is therefore complementary to finite-command release rather than a substitute: it protects against outsiders, whereas finite-command release limits what any recipient of the message can learn. The abstention symbol introduced below is sent as a regular fixed-length message, so abstaining does not change packet timing or size. Timing, traffic volume, and radio-frequency fingerprints are outside this model.

\subsection{Finite command release}
\label{sec:contract}

Let $X \in \mathbb{R}^{C \times T}$ be an EEG window, $Y \in \{0, \ldots, K-1\}$ the intended command, and $S$ the user identity. A fixed decoder on the transmitter outputs class probabilities $p_\theta(\cdot \mid X)$, predicted command $\widehat{Y} = \arg\max_y p_\theta(y \mid X)$, and top confidence $C = \max_y p_\theta(y \mid X)$. The transmitter constructs a finite message $M \in \Mset$ in one of two modes:
\begin{itemize}
\item \emph{Command only:} $M = \widehat{Y}$ with $|\Mset| = K$ ($\lceil \log_2 K \rceil$ bits).
\item \emph{Selective command or abstain:} $M \in \{0,\ldots,K-1,\perp\}$ with $|\Mset| = K+1$, emitting the abstention symbol $\perp$ when $C < \tau$ and $\widehat{Y}$ otherwise.
\end{itemize}

\begin{figure*}[t]
\centering
\resizebox{\textwidth}{!}{\input{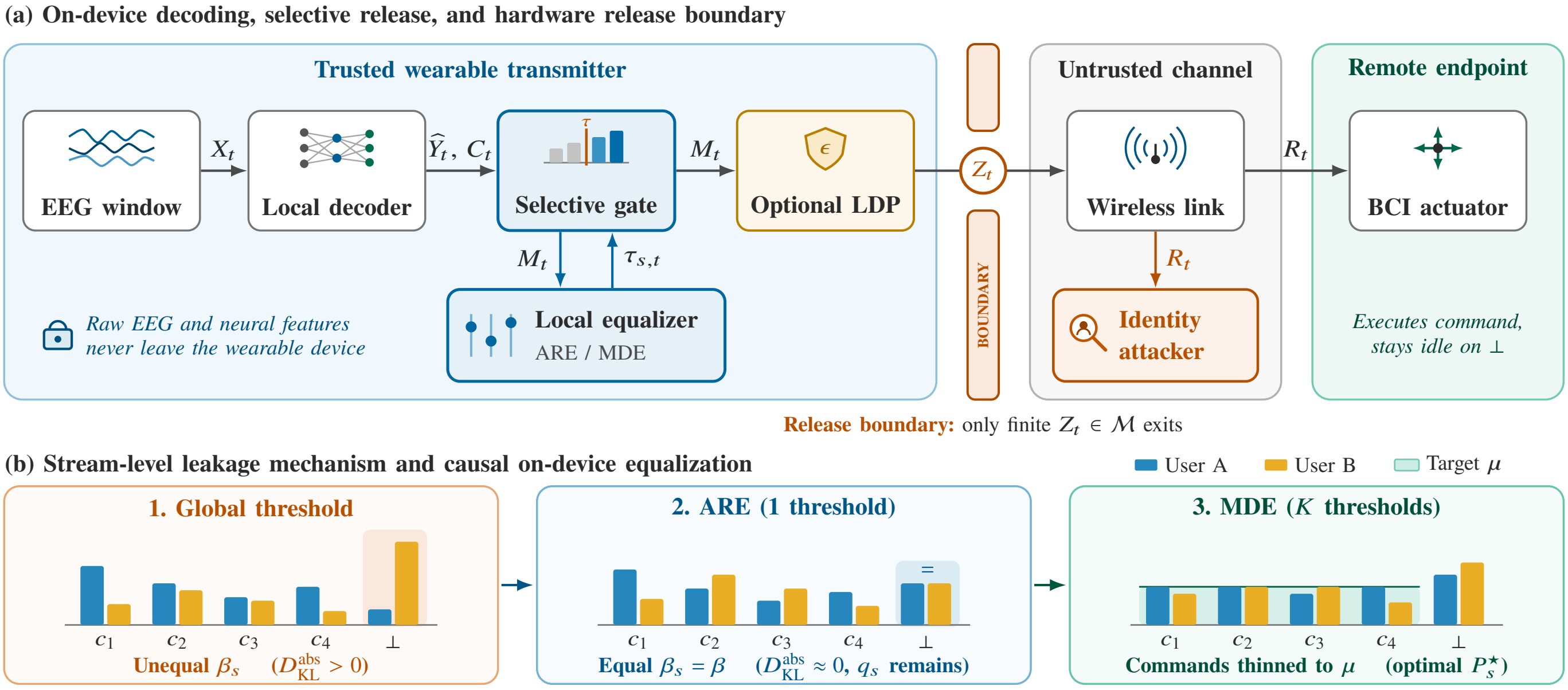}}
\caption{Overview of finite-command release and causal selective equalization. (a) Decoding, gating, and optional LDP run inside the trusted local transmitter, so only the finite message $Z_t$ crosses the release boundary. The selective gate abstains ($\perp$) when confidence $C_t$ falls below $\tau_{s,t}$, adapted causally from released messages $M_t$ by the local equalizer (ARE or MDE). (b) Schematic stream distributions for two wearers: a global threshold leaks identity through unequal abstention rates $\beta_s$, ARE equalizes $\beta_s = \beta$ while leaving command bias $q_s$, and MDE thins per-command release toward a common public target $\mu$.}
\label{fig:system}
\end{figure*}

Table~\ref{tab:capability} summarizes what the remote host can and cannot do under each interface. If local differential privacy is enabled, generalized randomized response maps $M$ to $Z = \RR(M)$, and otherwise $Z = M$. The transmitter sends $Z$ across the wireless link, yielding the observed symbol $R$ (Fig.~\ref{fig:system}).

\begin{table*}[t]
\centering
\footnotesize
\caption{Capabilities intentionally retained or forfeited at the remote endpoint under each release contract.}
\label{tab:capability}
\begin{tabular}{lcccc}
\toprule
Released object & Command & Safety abstention & New remote task & Signal inspection \\
\midrule
Raw or perturbed EEG & yes & yes & yes & yes \\
Learned or sanitized feature & yes & limited & limited & limited \\
Class posterior & yes & yes & trained labels only & no \\
Selective command ($K+1$ states) & yes & yes & no & no \\
Command only ($K$ states) & yes & no & no & no \\
\bottomrule
\end{tabular}
\end{table*}

\subsubsection{Single-release identity bound}
Finite-command release assumes the Markov chain
\begin{equation}
S \longrightarrow M \longrightarrow Z \longrightarrow R,
\label{eq:markov}
\end{equation}
meaning channel coding and physical noise add no identity information beyond $Z$. Writing Bayes vulnerability as $\Pg(S \mid O) = \sum_o \max_s P(S=s, O=o)$ \cite{smith2009qif,alvim2012gain} and the largest prior user probability as $\pmax = \max_s P(S=s)$, standard QIF data processing gives the following single-release certificate (proved in Appendix~\ref{app:proofs}).

\begin{proposition}[Single-release alphabet bound]
\label{prop:alphabet}
Under~\eqref{eq:markov}, any identity estimator observing $R$ satisfies
\begin{align}
\Pg(S \mid R) &\le \Pg(S \mid Z) \le \Pg(S \mid M) \nonumber \\
&\le \min\{1,\, |\Mset|\,\pmax\}.
\label{eq:alphabet}
\end{align}
\end{proposition}

In plain terms, observing a single $K$-symbol message can multiply an optimal observer's prior guessing probability by at most $K$, regardless of the attack algorithm. This bound is prior-dependent and applies to \emph{one} command: over $q$ commands, direct counting grows as $|\Mset|^q \pmax$ and becomes uninformative within a few commands, so longer transcripts must be audited empirically.

\subsubsection{Composition with feature-level defenses}
Perturbation and identity-removal defenses change what is released, not where decoding ends: they send a perturbed waveform or a sanitized feature $V$ and let the receiver compute the command $g(V)$. Finite-command release can be applied after any such defense by evaluating $g$ on the transmitter.

\begin{corollary}[Composition with feature-level defenses]
\label{cor:compose}
Let $V$ be any released object computed from the EEG of user $S$, and let $g$ map $V$ to a command in $\{0,\ldots,K-1\}$. Releasing $M_V = g(V)$ instead of $V$ leaves every command, and hence the task accuracy, unchanged, and
\begin{equation}
\Pg(S \mid M_V) \le \min\{\Pg(S \mid V),\; K\pmax,\; 1\}.
\label{eq:compose-defense}
\end{equation}
Any local differential privacy guarantee of $V$ carries over to $M_V$.
\end{corollary}

Corollary~\ref{cor:compose} holds for every defense and every implementation of it, because $S \to V \to M_V$ is a Markov chain (Appendix~\ref{app:proofs}). For privacy, a feature defense therefore never competes with finite-command release: whatever it achieves for $V$, the command of the same model leaks no more to an optimal observer. What the richer release buys is capability at the receiver (Table~\ref{tab:capability}), not privacy.

\subsubsection{Optional per-command LDP}
Generalized randomized response over $L = |\Mset|$ messages keeps $M$ with probability $p_{\mathrm{keep}} = e^\epsilon / (e^\epsilon + L - 1)$ and outputs each alternative with probability $(e^\epsilon + L - 1)^{-1}$. Because this holds uniformly across inputs, it gives pure per-command $\epsilon$-LDP across identities with $\delta=0$ \cite{warner1965randomized,dwork2006calibrating}, and physical transmission is post-processing.

\begin{proposition}[Posterior bound under local privacy]
\label{prop:ldp}
If $Z$ satisfies pure $\epsilon$-LDP across identities under~\eqref{eq:markov}, then
\begin{equation}
\Pg(S \mid R) \le \Pg(S \mid Z) \le \frac{e^\epsilon \pmax}{1 + (e^\epsilon - 1)\pmax}.
\label{eq:ldp}
\end{equation}
\end{proposition}

Equations~\eqref{eq:alphabet} and~\eqref{eq:ldp} are independent certificates, so the tighter bound applies, while $q$ commands compose to at most $q\epsilon$. Unlike the alphabet bound alone, LDP supplies a prior-independent likelihood-ratio guarantee against side information.

\subsection{Abstention-Rate Equalization (ARE)}
\label{sec:selective-method}

Sending every predicted command leaves an actuator exposed to false activations on uncertain trials. Adding an abstention state $\perp$ ($|\Mset| = K+1$) lets the actuator stay idle when $C < \tau$, raising the single-command alphabet bound by only $(K+1)/K$ while strongly reducing asymmetric actuator cost (where a false activation costs $\rho > 1$ and abstaining costs $1$).

However, EEG decoder confidence varies greatly across users. Under a single global threshold $\tau$, users with noisy signals emit $\perp$ much more often than users with clean signals. An observer of the command stream can then identify the user simply from how often $\perp$ appears. The exact information-theoretic mechanism follows from the KL divergence between user message distributions, which governs the asymptotic error rate of sequence identification \cite{cover2006elements}.

\begin{proposition}[KL chain-rule decomposition of selective-release leakage]
\label{prop:kl-decomp}
For user $s$, let selective release $M \in \{0,\ldots,K-1,\perp\}$ have abstention probability $\beta_s = P(M=\perp \mid S=s) \in (0,1)$ and conditional acted-command distribution $q_s(c) = P(M=c \mid M \neq \perp, S=s)$ for $c \in \{0,\ldots,K-1\}$. For any pair of users $(s, s')$,
\begin{align}
\DKL\!\big(P_s(M) \,\|\, P_{s'}(M)\big)
&= \underbrace{\DKL\!\big(\Bern(\beta_s) \,\|\, \Bern(\beta_{s'})\big)}_{\text{abstention-rate leak } (\ge 0)} \nonumber \\
&\quad + (1 - \beta_s)\,\DKL\!\big(q_s \,\|\, q_{s'}\big).
\label{eq:kl-decomp}
\end{align}
\end{proposition}

Proposition~\ref{prop:kl-decomp} (proved in Appendix~\ref{app:proofs}) has two direct consequences. First, whenever users abstain at different rates ($\beta_s \neq \beta_{s'}$), global thresholding adds a strictly positive abstention-rate leak (the first term of \eqref{eq:kl-decomp}). Second, setting $\beta_s = \beta$ for every user eliminates that term identically \emph{and} scales down the remaining command-bias term by $(1-\beta)$, which can even reduce sequence identification below that of the $K$-state hard command when low-confidence trials carry subject-specific prediction bias.

To achieve $\beta_s \approx \beta$ locally without server labels, model retraining, or future lookahead, we introduce \emph{Abstention-Rate Equalization (ARE)}. Inside the trusted transmitter, user $s$ initializes a personal threshold $\tau_{s,0}$ at the empirical $\beta$-quantile of local calibration confidences (enrolment run 0). During online operation, after deciding $M_t = \perp$ if $C_t < \tau_{s,t}$ and $M_t = \widehat{Y}_t$ otherwise, the transmitter updates $\tau_{s,t}$ causally via a Robbins-Monro stochastic quantile tracker \cite{robbins1951stochastic}, the kind of update that adaptive conformal inference uses to hold a coverage level under distribution shift \cite{gibbs2021adaptive}:
\begin{equation}
\tau_{s,t+1} = \mathrm{clip}\!\left(\tau_{s,t} - \eta(\mathbb{I}[C_t < \tau_{s,t}] - \beta),\; \tfrac{1}{K},\; 1\right),
\label{eq:rm-update}
\end{equation}
with $\eta = 0.03$. When the user abstains more often than $\beta$, $\tau_{s,t}$ steps down, and when the user abstains less often, it steps up. The update stores one scalar per device, transmits no threshold metadata over the radio link, adapts cleanly to cross-session confidence drift, and preserves the exact $(K+1)$-state alphabet bound.

\subsection{Message-Distribution Equalization (MDE)}
\label{sec:parity-method}

Equalizing the abstention rate leaves the second term of \eqref{eq:kl-decomp}: users still differ in how often each command is released, because a decoder predicts some commands more often for some users than for others. A transmitter can withhold a predicted command but cannot replace it, so user $s$ can reach exactly the message distributions with $P_s(M=c) \le r_s(c)$ for every command, where $r_s(c) = P(\widehat{Y}=c \mid S=s)$. We fix a public target $\mu$ on $\Mset$, the same for every device, with $\mu(\perp)=\beta$ and $\mu(c)=(1-\beta)w_c$ (equal shares $w_c = 1/K$ in all experiments), and ask how close to $\mu$ each device can come by abstaining.

\begin{proposition}[Optimal thinning]
\label{prop:thinning}
Let $\lambda_s \ge 1$ be the unique solution of $\sum_{c} \min\{r_s(c), \lambda\mu(c)\} + \lambda\beta = 1$, and let
\begin{equation}
P^\star_s(c) = \min\{r_s(c),\, \lambda_s\mu(c)\}, \qquad P^\star_s(\perp) = \lambda_s\beta .
\label{eq:thinning}
\end{equation}
Among the message distributions that user $s$ can reach by abstaining, $P^\star_s$ is the unique minimizer of $\DKL(P \,\|\, \mu)$, and it also minimizes $\DKL(\mu \,\|\, P)$ and every other $f$-divergence from $\mu$. It equals $\mu$ if and only if $r_s(c) \ge \mu(c)$ for every command. If the messages of a user are independent draws, then for any population of users
\begin{equation}
I(S; M_1,\ldots,M_q) \;\le\; q\,\mathbb{E}_S\big[\DKL(P_S \,\|\, \mu)\big],
\label{eq:parity-bound}
\end{equation}
and $P^\star_s$ minimizes the term of user $s$ on the right without any knowledge of the other users.
\end{proposition}

A user whose decoder predicts every command often enough therefore releases exactly $\mu$. All such users send identically distributed messages, and the stream carries no information about which of them is speaking, however many commands are observed. A user for whom some command is predicted too rarely releases every prediction of that command, thins the other commands to a common level, and abstains at rate $\lambda_s\beta > \beta$. This extra abstention is the price of the rule.

\emph{Message-Distribution Equalization (MDE)} reaches $P^\star_s$ with one threshold per command. The transmitter sends $M_t = \widehat{Y}_t$ if $C_t \ge \tau_{s,t}(\widehat{Y}_t)$ and $\perp$ otherwise, and then updates every threshold:
\begin{equation}
\begin{aligned}
\tau_{s,t+1}(c) = \mathrm{clip}\!\Big(&\tau_{s,t}(c) + \eta\big[\tfrac{\beta}{w_c}\,\mathbb{I}[M_t = c] \\
&- (1-\beta)\,\mathbb{I}[M_t = \perp]\big],\; \tfrac{1}{K},\; 1\Big),
\end{aligned}
\label{eq:parity-update}
\end{equation}
with the same step $\eta = 0.03$. Releasing a command raises its own threshold, and an abstention lowers all of them. If all commands share one threshold and one share $w=1$, \eqref{eq:parity-update} reduces to \eqref{eq:rm-update}. The mean update vanishes exactly when the message distribution is $P^\star_s$, and it follows the negative gradient of a convex function of the release rates (Appendix~\ref{app:proofs}). The initial thresholds solve \eqref{eq:thinning} on the enrolment run. The device stores $K$ numbers, needs no labels, sends no side information, and keeps the $(K+1)$-state alphabet bound.

\section{Experimental setup}
\label{sec:protocols}

\subsection{Datasets}
We evaluate finite-command release and selective equalization on two independent motor-imagery ecosystems and confirm MDE on a third corpus. \emph{PhysioNet EEGMMIDB} \cite{goldberger2000physiobank,schalk2004bci2000,schalk2009eegmmidb} has 64 channels at 160 Hz from 109 volunteers performing left-vs-right fist imagery (runs 4, 8, 12) and both-fists-vs-both-feet imagery (runs 6, 10, 14). Following Meng et al.~\cite{meng2023identity} and Chen et al.~\cite{chen2025userwise}, we rotate across runs 4, 8, and 12, which we call \emph{held-out runs} because they belong to one recording session rather than separate days. \emph{Graz BCI Competition IV-2a} \cite{tangermann2012bci4} has 22 channels at 250 Hz from 9 subjects and 4 motor-imagery classes (left hand, right hand, feet, tongue), with 5,184 trials recorded across two independent separate-day sessions (T and E, 288 trials per subject per session). The cursor-control corpus of Stieger et al.~\cite{stieger2021continuous} has 62 channels at 1000 Hz from 62 participants who moved a cursor with four motor-imagery commands (right hand, left hand, both hands, rest) in sessions of 450 trials. We use the first two sessions of every participant (\meqTrials{} trials), which lie a median of \meqGapMedian{} days apart (\meqGapMin{} to \meqGapMax), and 33 participants followed a mindfulness course in between~\cite{stieger2021mindfulness}. Following the defaults of MOABB~\cite{jayaram2018moabb}, we take 60 channels, the 8 to 32 Hz band, and the 3 s after target onset, resampled to 128 Hz. Unlike that loader we keep the trials whose feedback ended within one second (\meqShortShare{} of all trials, between \meqShortMin{} and \meqShortMax{} per session), because dropping them would give each user a different command mix.

\subsection{Decoders and held-out users}
\label{sec:settings}
All stream and selective-release results come from decoders that never saw the tested users, in seven settings. Two PhysioNet settings have five subject groups: the binary task with the 15 official AGTCNet checkpoints~\cite{lim2025agtcnet,lim2025agtcnetcode} (103 subjects), and the four-class task with an EEGNet~\cite{lawhern2018eegnet} trained by subject-grouped five-fold cross-validation (CV) on all 105 subjects (three seeds per fold, 60 epochs, \selFcCvAcc{} mean held-out accuracy). Three settings have a single cohort: four-class PhysioNet with the official AGTCNet and with an EEGNet trained on the same source subjects (the same 50 held-out subjects for both), and four-class BCI IV-2a with leave-one-subject-out (LOSO) AGTCNet (9 subjects, two separate-day sessions). The three four-class PhysioNet settings share subjects and are not independent of each other. The last two settings are the two streams of the Stieger corpus, where EEGNet decoders trained with the same recipe by subject-grouped five-fold CV (three seeds) reach \meqAcc{} accuracy on users they never saw. In every setting the device calibrates and the attacker enrols on a user's first run or session, and both then operate on that user's later trials in recording order. On the Stieger corpus enrolment is the first half of the first session (225 trials). The \emph{same-session} stream is its second half, and the \emph{later-session} stream is the whole second session.

\subsection{Metrics and direction}
Task quality is measured by balanced command accuracy (BCA, mean recall across classes, \emph{higher is better}). Actuator safety is measured by false-activation rate (FAR, fraction of trials emitting a wrong non-abstain command, \emph{lower is better}) and asymmetric cost $c_\rho$ (penalty $\rho$ per false activation, $1$ per abstention, $0$ per correct action, \emph{lower is better}). Identity exposure is measured by top-1 user identification accuracy (identity top-1, abbreviated UIA, or ID in tables, \emph{lower is better}).

\subsection{Identity attackers and statistics}
\label{sec:attackers}
Continuous features face five attackers (gallery-$z$-scored nearest centroid, shrinkage linear discriminant analysis (LDA), logistic regression, a linear support vector machine (SVM), and a radial-basis-function (RBF) SVM), while discrete scalar messages face a Laplace-smoothed categorical maximum a posteriori attacker. For a stream of $q$ messages the attacker sums the log-likelihoods of the messages under each user's enrolment frequencies and is scored on 400 resampled blocks per user. It chooses among the users of one held-out group, or of the whole cohort in the single-cohort settings, so chance is the reciprocal of their number, averaged over the groups. Where we write that $q$ commands identify a share of users, we mean the share of these blocks that the attacker assigns to the correct user. All newly added studies use deterministic tie breaking (lowest subject index on ties), so that results do not depend on hardware-specific sort order. Confirmatory $p$-values use two-sided one-sample paired $t$-tests over five independent units ($df=4$, exact sample standard deviation) with Holm-Bonferroni correction across the seven primary tests (Table~\ref{tab:tests}). Selective release on the two grouped corpora uses paired $t$-tests over the five subject groups. MDE was first evaluated on the same five settings and then tested once on the Stieger corpus under a protocol fixed before any release rule was run there: the decoder recipe, the rules, the attacker, one primary comparison (identity over 64 commands at $\beta=0.20$ in the same session, paired $t$-test over five subject groups), and the secondary analyses of Table~\ref{tab:parity-analyses}. Analyses added after that confirmation are marked post hoc where they are reported. The 50-subject and 9-subject settings have a single cohort, so we report post hoc subject-level intervals there (percentile bootstrap over subjects, 20,000 resamples) and two-sided sign-flip permutation tests on per-subject paired differences, with the attacker held fixed. With nine subjects a percentile interval can exclude zero where the sign-flip test does not reject, and in that case our conclusions follow the test. The audit of adversarial censoring and the certified-noise comparison use five seeds as units, with the adversary weights fixed after one development run on a separate seed. Table~\ref{tab:protocol-map} in Appendix~\ref{app:tables} summarizes all studies, splits, and supported conclusions in one place.

\section{Results}
\label{sec:results}

The results follow the argument in four steps. Sections~\ref{sec:res-heldout} to~\ref{sec:res-audit} show what command-only release buys against releases that keep a signal or a feature. Section~\ref{sec:res-streams} shows what a command stream still reveals. Sections~\ref{sec:res-selective} and~\ref{sec:res-parity} evaluate ARE and MDE, and Section~\ref{sec:res-compute} benchmarks on-device computational footprint.

\subsection{Command against feature release}
\label{sec:res-heldout}
\label{sec:res-bci2a}

\subsubsection{Unseen subjects on 15 official AGTCNet checkpoints}
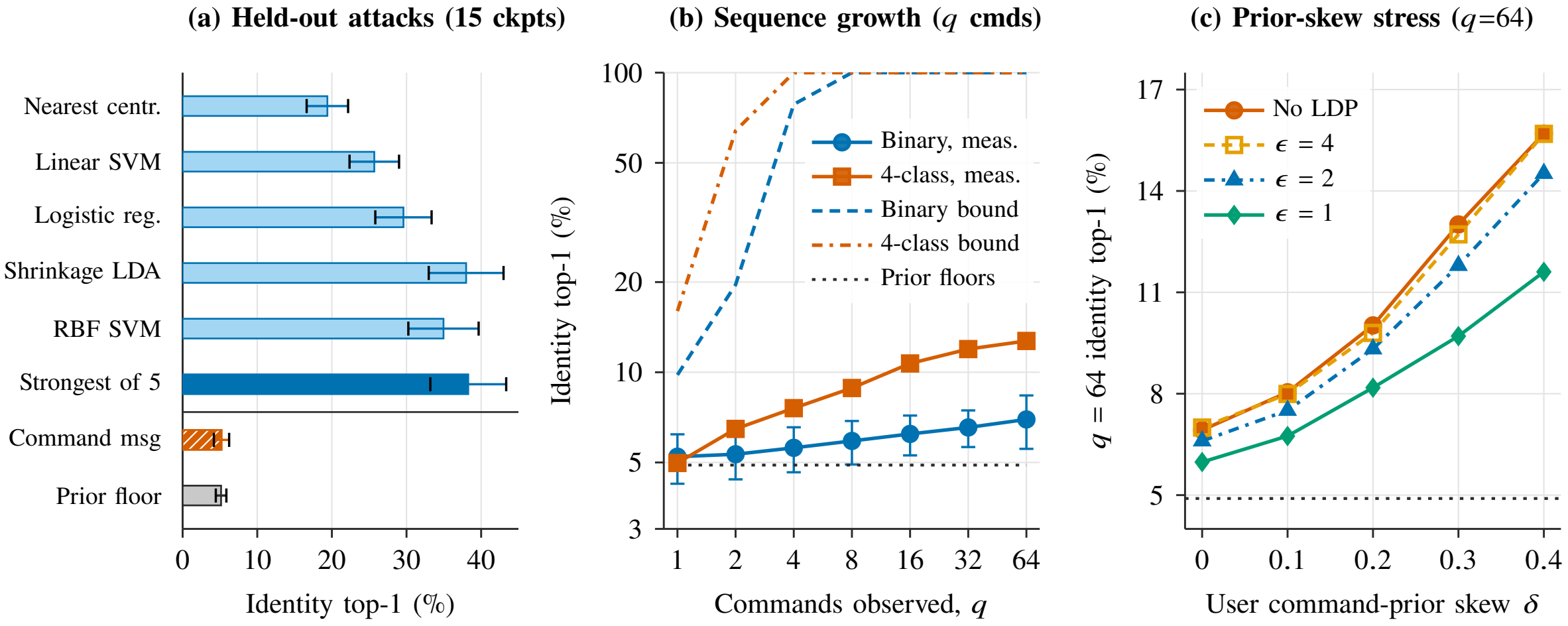
\begin{figure*}[t]
\centering
\begin{tikzpicture}
\begin{groupplot}[
  group style={group size=3 by 1,horizontal sep=1.45cm},
  nc/axis,
  height=4.55cm,
]
\nextgroupplot[
  title={(a) Held-out attacks (15 ckpts)},
  width=3.35cm,
  xbar,
  bar width=5.6pt,
  bar shift=0pt,
  xmin=0,xmax=45,
  ymin=0.4,ymax=8.6,
  xtick={0,10,20,30,40},
  ytick={1,...,8},
  yticklabels={Prior floor,Command msg,Strongest of 5,RBF SVM,
    Shrinkage LDA,Logistic reg.,Linear SVM,Nearest centr.},
  y tick label style={font=\scriptsize},
  xlabel={Identity top-1 (\%)},
  ymajorgrids=false,
  major y tick style={draw=none},
  error bars/x dir=both,error bars/x explicit,
]
\addplot[fill=okSky!55,draw=okBlue,line width=0.5pt,
  restrict y to domain=3.5:8.5]
  table[x=mean,y=pos,x error=err]{\heldoutBars};
\addplot[fill=okBlue,draw=okBlue,line width=0.5pt,
  restrict y to domain=2.5:3.5]
  table[x=mean,y=pos,x error=err]{\heldoutBars};
\addplot[fill=okVermillion,draw=okVermillion,line width=0.5pt,
  postaction={pattern=north east lines,pattern color=white},
  restrict y to domain=1.5:2.5]
  table[x=mean,y=pos,x error=err]{\heldoutBars};
\addplot[fill=midGrey!45,draw=inkGrey,line width=0.5pt,
  restrict y to domain=0.5:1.5]
  table[x=mean,y=pos,x error=err]{\heldoutBars};
\draw[inkGrey,line width=0.5pt] (axis cs:0,2.5) -- (axis cs:45,2.5);

\nextgroupplot[
  title={(b) Sequence growth ($q$ cmds)},
  width=3.75cm,
  xmode=log,log basis x=2,
  ymode=log,
  xmin=0.85,xmax=75,
  ymin=3,ymax=100,
  xtick={1,2,4,8,16,32,64},
  xticklabels={1,2,4,8,16,32,64},
  ytick={3,5,10,20,50,100},
  yticklabels={3,5,10,20,50,100},
  xlabel={Commands observed, $q$},
  ylabel={Identity top-1 (\%)},
  legend style={at={(0.985,0.90)},anchor=north east},
]
\addplot[okBlue,solid,mark=*,mark options={fill=okBlue},
  error bars/y dir=both,error bars/y explicit]
  table[x=q,y=mean,
    y error plus expr=\thisrow{high}-\thisrow{mean},
    y error minus expr=\thisrow{mean}-\thisrow{low}]{\seqBinary};
\addlegendentry{Binary, meas.}
\addplot[okVermillion,solid,mark=square*,mark options={fill=okVermillion}]
  table[x=q,y=mean]{\seqFour};
\addlegendentry{4-class, meas.}
\addplot[okBlue,densely dashed,mark=none] table[x=q,y=bound]{\seqBinary};
\addlegendentry{Binary bound}
\addplot[okVermillion,dashdotted,mark=none] table[x=q,y=bound]{\seqFour};
\addlegendentry{4-class bound}
\addplot[inkGrey,dotted,line width=0.8pt,mark=none] table[x=q,y=prior]{\seqBinary};
\addlegendentry{Prior floors}

\nextgroupplot[
  title={(c) Prior-skew stress ($q{=}64$)},
  width=3.75cm,
  xmin=-0.02,xmax=0.42,
  ymin=4.0,ymax=17.5,
  xtick={0.0,0.1,0.2,0.3,0.4},
  ytick={5,8,11,14,17},
  xlabel={User command-prior skew $\delta$},
  ylabel={$q=64$ identity top-1 (\%)},
  legend style={at={(0.03,0.97)},anchor=north west},
]
\addplot[inkGrey,dotted,line width=0.8pt,forget plot] coordinates {(-0.02,4.90) (0.42,4.90)};
\addplot[okVermillion,solid,mark=*,mark options={fill=okVermillion}]
  table[x=delta,y=none]{\skewStress};
\addlegendentry{No LDP}
\addplot[okOrange,densely dashed,mark=square,mark options={solid}]
  table[x=delta,y=eps4]{\skewStress};
\addlegendentry{$\epsilon=4$}
\addplot[okBlue,dashdotted,mark=triangle*,mark options={solid,fill=okBlue}]
  table[x=delta,y=eps2]{\skewStress};
\addlegendentry{$\epsilon=2$}
\addplot[okGreen,solid,mark=diamond*,mark options={fill=okGreen}]
  table[x=delta,y=eps1]{\skewStress};
\addlegendentry{$\epsilon=1$}
\end{groupplot}
\end{tikzpicture}
\caption{Held-out AGTCNet audit (15 checkpoints, five-group 95\% CIs). (a) Feature attacks versus command release. (b) Sequence identification over $q$ commands. (c) $q=64$ prior-skew stress test across LDP budgets.}
\label{fig:heldout}
\end{figure*}

Applied without retraining to all 15 official AGTCNet checkpoints~\cite{lim2025agtcnet,lim2025agtcnetcode} (103 subjects excluded from decoder training, grouped into five folds of 22, 21, 22, 21, and 17), command-only release preserves $86.61\%$ BCA while lowering the strongest of five feature attacks from $38.27\%$ to $5.21\%$ (Fig.~\ref{fig:heldout}a). The five-group reduction is $33.06$ percentage points (95\% confidence interval [CI] $27.75$ to $38.38$, $t(4)=17.26$, Holm $p=4.6\times10^{-4}$). The drop does not rely on picking the strongest attack per checkpoint: shrinkage LDA alone averages $37.99\%$. Message attack accuracy differs from the $5.15\%$ empirical prior by $0.06$ points ($t(4)=0.33$, $p=0.758$), which is non-rejection rather than proof of equivalence. The mean single-command alphabet bound is $10.30\%$. Looking across individual users on held-out runs 1 and 2 reveals wide spread: per-subject BCA spans $58.33\%$ to $100.00\%$ (median $89.29\%$), predicted class-1 frequencies span $30.95\%$ to $74.44\%$ (despite nearly balanced true labels of $46.67\%$ to $53.33\%$), and deterministic-tie per-subject categorical recall spans $0\%$ to $39.29\%$. Low average attack accuracy therefore does not guarantee uniform individual privacy.

\begin{table*}[t]
\centering
\footnotesize
\caption{Graz BCI IV-2a four-class replication before channel noise (9 subjects, 2 separate-day sessions, 5 seeds, 95\% CIs, prior $11.11\%$, bound $44.44\%$).}
\label{tab:bci2a}
\begin{tabular}{llcc}
\toprule
Released object & Payload & BCA (\%) & Identity top-1 (\%) \\
\midrule
\bciTwoACleanRows
\bottomrule
\end{tabular}
\end{table*}

\subsubsection{Four classes and separate days on BCI IV-2a}
Table~\ref{tab:bci2a} tests whether our findings generalize beyond PhysioNet and binary imagery using the separate-day four-class Graz BCI IV-2a dataset (9 subjects, 22 channels, 250 Hz, 5 seeds $\times$ 2 leave-one-session-out folds, uniform prior $11.11\%$, four-class alphabet bound $44.44\%$). The privacy separation is even larger across separate days. Before channel noise, native 64-D EEGNet features yield $53.85\%$ BCA with $77.24\%$ cross-day identity top-1, and even the four-dimensional softmax posterior leaks $38.87\%$ identity ($3.5\times$ the prior). Two-bit command-only release preserves the full $53.85\%$ BCA while cutting cross-day identity by $59.08$ points relative to native features and $20.71$ points relative to posteriors, down to $18.16\%$. The command itself is not at the prior, however ($18.16\%$ against $11.11\%$), which Section~\ref{sec:res-streams} takes up.

\subsection{Perturbation baselines}
\label{sec:res-matched}

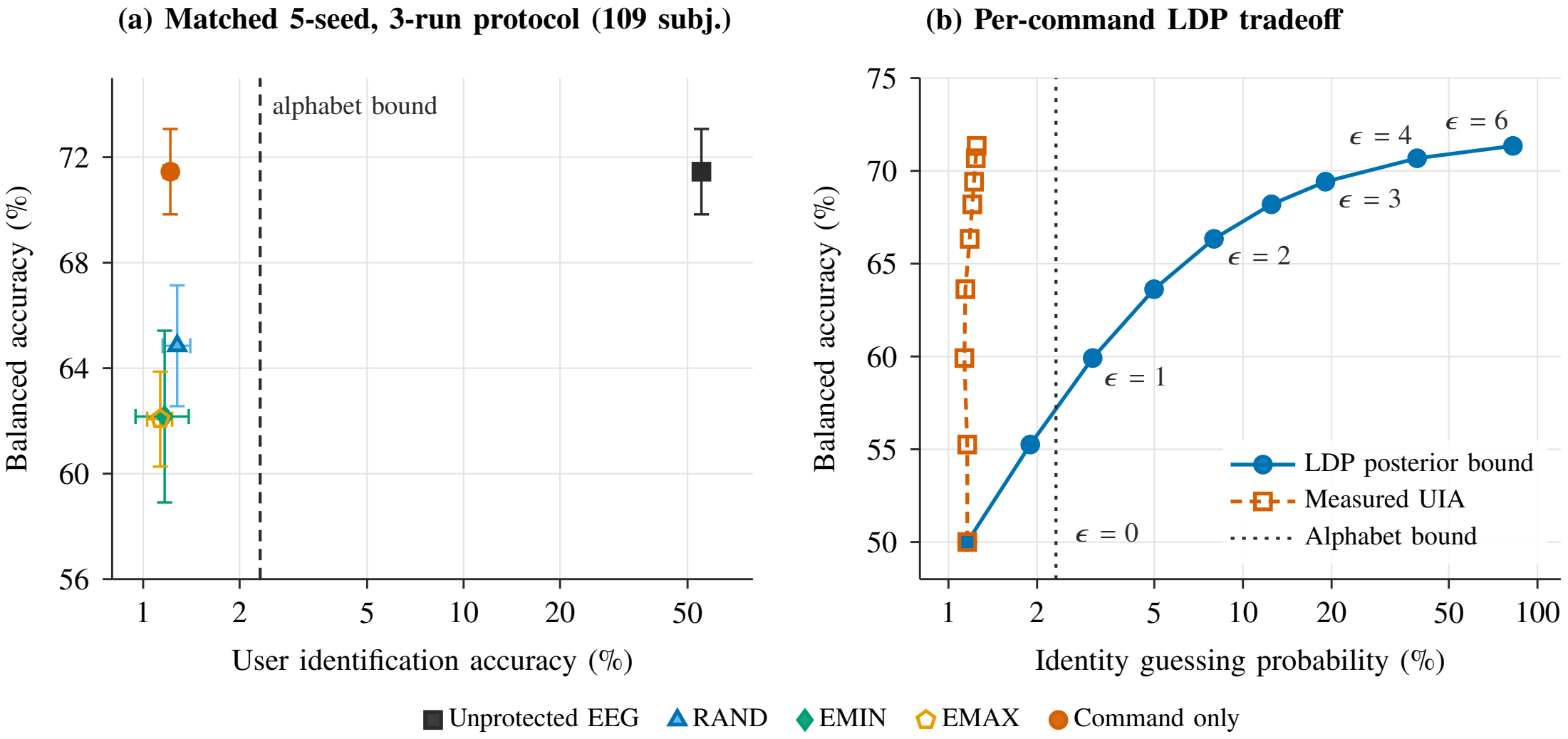
\begin{figure*}[t]
\centering
\begin{tikzpicture}
\begin{groupplot}[
  group style={group size=2 by 1,horizontal sep=1.55cm},
  nc/axis,
  width=5.95cm,height=4.65cm,
  xmode=log,
  log ticks with fixed point,
  ylabel={Balanced accuracy (\%)},
]
\nextgroupplot[
  title={(a) Matched 5-seed, 3-run protocol (109 subj.)},
  xmin=0.8,xmax=80,
  ymin=56,ymax=75,
  xtick={1,2,5,10,20,50},
  ytick={56,60,64,68,72},
  xlabel={User identification accuracy (\%)},
  legend to name=matchedLegend,
  legend columns=5,
  legend style={/tikz/every even column/.append style={column sep=6pt},
    font=\scriptsize,draw=none,fill=none},
  error bars/x dir=both,error bars/x explicit,
  error bars/y dir=both,error bars/y explicit,
]
\addplot[inkGrey,densely dashed,line width=0.8pt,forget plot] coordinates {(2.318,56) (2.318,75)};
\addplot[only marks,mark=square*,inkGrey,mark options={fill=inkGrey}]
  table[x=x,y=y,x error=xerr,y error=yerr]{\matchedUnprotected};
\addlegendentry{Unprotected EEG}
\addplot[only marks,mark=triangle*,okSky,mark options={fill=okSky,draw=okBlue},mark size=2.4pt]
  table[x=x,y=y,x error=xerr,y error=yerr]{\matchedRand};
\addlegendentry{RAND}
\addplot[only marks,mark=diamond*,okGreen,mark options={fill=okGreen},mark size=2.4pt]
  table[x=x,y=y,x error=xerr,y error=yerr]{\matchedEmin};
\addlegendentry{EMIN}
\addplot[only marks,mark=pentagon,okOrange,mark options={line width=0.9pt},mark size=2.4pt]
  table[x=x,y=y,x error=xerr,y error=yerr]{\matchedEmax};
\addlegendentry{EMAX}
\addplot[only marks,mark=*,okVermillion,mark options={fill=okVermillion}]
  table[x=x,y=y,x error=xerr,y error=yerr]{\matchedClosure};
\addlegendentry{Command only}
\node[nc/annot,anchor=north west] at (axis cs:2.45,74.5) {alphabet bound};

\nextgroupplot[
  title={(b) Per-command LDP tradeoff},
  xmin=0.8,xmax=120,
  ymin=48,ymax=75,
  xtick={1,2,5,10,20,50,100},
  ytick={50,55,60,65,70,75},
  xlabel={Identity guessing probability (\%)},
  legend style={at={(0.98,0.03)},anchor=south east},
]
\addplot[okBlue,solid,mark=*,mark options={fill=okBlue}]
  table[x=bound,y=bca]{\ldpFrontier};
\addlegendentry{LDP posterior bound}
\addplot[okVermillion,densely dashed,mark=square,mark options={solid}]
  table[x=uia,y=bca]{\ldpFrontier};
\addlegendentry{Measured UIA}
\addplot[inkGrey,dotted,line width=0.8pt] coordinates {(2.318,48) (2.318,75)};
\addlegendentry{Alphabet bound}
\node[nc/annot,anchor=west] at (axis cs:2.55,50.5) {$\epsilon=0$};
\node[nc/annot,anchor=north west] at (axis cs:3.2,59.7) {$\epsilon=1$};
\node[nc/annot,anchor=north west] at (axis cs:8.4,66.2) {$\epsilon=2$};
\node[nc/annot,anchor=north west] at (axis cs:20.0,69.3) {$\epsilon=3$};
\node[nc/annot,anchor=south east] at (axis cs:39.0,71.2) {$\epsilon=4$};
\node[nc/annot,anchor=south east] at (axis cs:82.5,72.0) {$\epsilon=6$};
\end{groupplot}
\node[anchor=north] at ($(group c1r1.south)!0.5!(group c2r1.south) + (0,-0.95cm)$)
  {\pgfplotslegendfromname{matchedLegend}};
\end{tikzpicture}
\caption{Matched five-seed, three-run PhysioNet protocol (109 subjects, 95\% CIs). (a) Accuracy versus user identification for perturbations and command release. (b) Per-command LDP tradeoff versus the alphabet bound.}
\label{fig:matched}
\end{figure*}

\begin{table*}[t]
\centering
\footnotesize
\setlength{\tabcolsep}{3.5pt}
\caption{Matched PhysioNet protocol (109 subjects, means $\pm$ 95\% half-widths, \%). RAND, EMIN, and EMAX follow the released code of Chen et al.~\cite{chen2025userwise}, and only command release forfeits remote reuse.}
\label{tab:matched}
\begin{tabular}{llccccc}
\toprule
Method & Released object & BCA (\%) & UIA (\%) & Task loss (pts) & Holm $p$ & Bound (\%) \\
\midrule
\matchedAllRows
\bottomrule
\end{tabular}
\end{table*}

Under the matched five-seed, three-run PhysioNet protocol (109 subjects, 4,918 trials, evaluated before channel noise), unprotected EEG attains $71.45\%$ BCA and $55.25\%$ UIA (Fig.~\ref{fig:matched} and Table~\ref{tab:matched}). Command-only release leaves every local prediction unchanged ($71.45\%$ BCA) at $1.22\%$ UIA, inside its $2.32\%$ single-command alphabet bound ($\pmax = 0.01159$). The three training-only EEG perturbations of Chen et al.~\cite{chen2025userwise}, implemented from the authors' released code, reach a similar empirical UIA ($1.13\%$ to $1.28\%$) while keeping a perturbed EEG waveform available remotely, but lose $6.60$ (RAND, Holm $p=0.020$), $9.29$ (EMIN, Holm $p=0.020$), and $9.38$ (EMAX, Holm $p=4.6\times10^{-4}$) BCA points in this single-run training regime. (In their original two-run, 4 s, 160 Hz protocol, Chen et al.~\cite{chen2025userwise} reported task losses of at most $1.9$ points, so our losses are specific to the lower-data Meng setting.)

Fig.~\ref{fig:matched}b contrasts the LDP posterior bound with the alphabet bound on the same command release. At $\epsilon=1$, BCA falls to $59.9\%$ ($1.13\%$ UIA) with LDP bound $3.09\%$. At $\epsilon=4$, BCA stays at $70.68\%$ ($1.24\%$ UIA), and the LDP bound loosens to $39.03\%$ while the independent alphabet bound stays at $2.32\%$. The tiny $\epsilon=4$ UIA differences above the empirical prior ($+0.08$ points, Holm $p=0.066$) and EMAX ($+0.11$ points, Holm $p=0.079$) do not survive Holm correction and remain exploratory.

\subsection{Identity removal baselines}
\label{sec:res-audit}

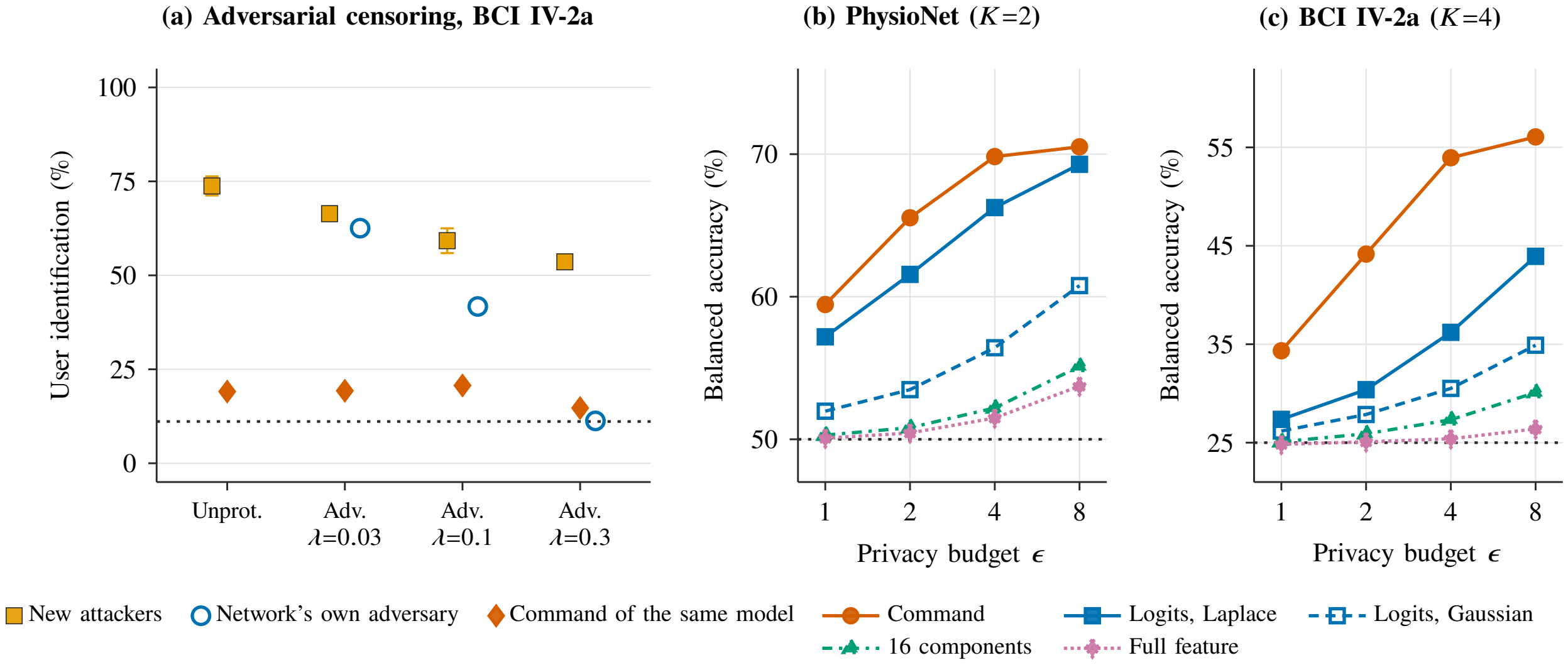
\begin{figure*}[t]
\centering
\begin{tikzpicture}
\begin{groupplot}[
  group style={group size=3 by 1,horizontal sep=1.55cm},
  nc/axis,
  height=4.35cm,
]

\nextgroupplot[
  title={(a) Adversarial censoring, BCI IV-2a},
  width=5.2cm,
  xmin=0.4,xmax=\audBciXmax,
  ymin=-5,ymax=105,
  xtick={1,...,\audBciCount},
  xticklabels/.expand once=\audBciTicks,
  x tick label style={align=center,font=\scriptsize},
  ytick={0,25,50,75,100},
  ylabel={User identification (\%)},
  xmajorgrids=false,
  legend to name=auditLegend,
  legend columns=3,
  legend style={/tikz/every even column/.append style={column sep=7pt},
    font=\scriptsize,draw=none,fill=none},
  error bars/y dir=both,error bars/y explicit,
]
\addplot[inkGrey,dotted,line width=0.8pt,forget plot] coordinates {(0.4,11.11) (\audBciXmax,11.11)};
\addplot[only marks,mark=square*,okOrange,mark size=2.4pt,mark options={fill=okOrange,draw=inkGrey,line width=0.3pt}]
  table[x expr=\thisrow{pos}-0.13,y=val,y error=err]{\auditBciFresh};
\addlegendentry{New attackers}
\addplot[only marks,mark=o,okBlue,mark size=2.6pt,line width=1.0pt]
  table[x expr=\thisrow{pos}+0.13,y=val]{\auditBciOwn};
\addlegendentry{Network's own adversary}
\addplot[only marks,mark=diamond*,okVermillion,mark size=2.8pt,mark options={fill=okVermillion}]
  table[x=pos,y=val]{\auditBciCmd};
\addlegendentry{Command of the same model}

\nextgroupplot[
  title={(b) PhysioNet ($K{=}2$)},
  width=3.25cm,
  xmode=log,log basis x=2,
  xmin=0.8,xmax=10,
  xtick={1,2,4,8},xticklabels={1,2,4,8},
  ymin=47,ymax=76,
  ytick={50,60,70},
  xlabel={Privacy budget $\epsilon$},
  ylabel={Balanced accuracy (\%)},
  legend to name=certLegend,
  legend columns=3,
  legend style={/tikz/every even column/.append style={column sep=7pt},
    font=\scriptsize,draw=none,fill=none},
]
\addplot[inkGrey,dotted,line width=0.8pt,forget plot] coordinates {(0.8,\certPnChance) (10,\certPnChance)};
\addplot[okVermillion,solid,mark=*,mark options={fill=okVermillion}]
  table[x=eps,y=command]{\certPn};
\addlegendentry{Command}
\addplot[okBlue,solid,mark=square*,mark options={fill=okBlue}]
  table[x=eps,y=laplace]{\certPn};
\addlegendentry{Logits, Laplace}
\addplot[okBlue,densely dashed,mark=square,mark options={solid,fill=white}]
  table[x=eps,y=logits]{\certPn};
\addlegendentry{Logits, Gaussian}
\addplot[okGreen,dashdotted,mark=triangle*,mark options={fill=okGreen},mark size=2.5pt]
  table[x=eps,y=pca]{\certPn};
\addlegendentry{16 components}
\addplot[okPurple,densely dotted,mark=diamond*,mark options={fill=okPurple},mark size=2.6pt]
  table[x=eps,y=full]{\certPn};
\addlegendentry{Full feature}

\nextgroupplot[
  title={(c) BCI IV-2a ($K{=}4$)},
  width=3.25cm,
  xmode=log,log basis x=2,
  xmin=0.8,xmax=10,
  xtick={1,2,4,8},xticklabels={1,2,4,8},
  ymin=21,ymax=63,
  ytick={25,35,45,55},
  xlabel={Privacy budget $\epsilon$},
  ylabel={Balanced accuracy (\%)},
]
\addplot[inkGrey,dotted,line width=0.8pt,forget plot] coordinates {(0.8,\certBciChance) (10,\certBciChance)};
\addplot[okVermillion,solid,mark=*,mark options={fill=okVermillion}]
  table[x=eps,y=command]{\certBci};
\addplot[okBlue,solid,mark=square*,mark options={fill=okBlue}]
  table[x=eps,y=laplace]{\certBci};
\addplot[okBlue,densely dashed,mark=square,mark options={solid,fill=white}]
  table[x=eps,y=logits]{\certBci};
\addplot[okGreen,dashdotted,mark=triangle*,mark options={fill=okGreen},mark size=2.5pt]
  table[x=eps,y=pca]{\certBci};
\addplot[okPurple,densely dotted,mark=diamond*,mark options={fill=okPurple},mark size=2.6pt]
  table[x=eps,y=full]{\certBci};

\end{groupplot}
\node[anchor=north] at ($(group c1r1.south) + (0,-1.05cm)$)
  {\pgfplotslegendfromname{auditLegend}};
\node[anchor=north] at ($(group c2r1.south)!0.5!(group c3r1.south) + (0,-1.05cm)$)
  {\pgfplotslegendfromname{certLegend}};
\end{tikzpicture}
\caption{Feature removal and certified release (five seeds). (a) Adversarial censoring on BCI IV-2a: each released feature as seen by the network's own adversary and by new attackers, and the command of the same model, with 95\% CI bars. (b), (c) Balanced accuracy of a release with privacy budget $\epsilon$, where Gaussian noise gives $(\epsilon, 10^{-5})$-LDP. Dotted lines mark chance.}
\label{fig:audit}
\end{figure*}

\begin{table*}[t]
\centering
\scriptsize
\setlength{\tabcolsep}{5pt}
\caption{Identity removal on BCI IV-2a with leave-one-session-out evaluation (nine users, chance \audBciChance). Published values are quoted as reported, and n/r denotes not reported.}
\label{tab:audit}
\begin{tabular}{lcccc}
\toprule
 & & \multicolumn{3}{c}{User identification (\%)} \\
\cmidrule(lr){3-5}
Released feature & BCA (\%) & Network's own classifier & New attackers on the feature & Command of the same model \\
\midrule
\auditBciRows
\bottomrule
\end{tabular}
\end{table*}

ID-RemovalNet~\cite{wang2025idremoval} is a recent identity-removal network for EEG that reports state-of-the-art decoding accuracy, and its code is not public. We therefore use its published results and do not reimplement it. On BCI IV-2a with leave-one-session-out evaluation it reports \pubIdrBca{} balanced accuracy with an EEGNet backbone, against \pubIdrRawBca{} without removal, and \pubIdrBestBca{} with its own feature extractor (Table~\ref{tab:audit}). Two points follow. First, Corollary~\ref{cor:compose} applies to it: releasing the command of ID-RemovalNet instead of its feature keeps the published accuracy, so its decoding gain is available to a command-only device and the two approaches do not compete. Second, its published identity accuracy after removal, \pubIdrUiaMin{} to \pubIdrUiaMax{} on this dataset, is the accuracy of the identity classifier that is part of the network. In all \pubIdrPairs{} published pairs of dataset and backbone this value is at most \pubIdrUiaMaxAll, below the level of guessing, which is \pubIdrChanceMin{} or more. An attacker who trains on the released feature can always fall back on guessing, so these values do not describe such an attacker, and no attack of that kind is reported in~\cite{wang2025idremoval}. They are therefore not comparable with the identity accuracies in this paper, which all come from attackers trained on the released object.

\subsubsection{An adversary inside the network underestimates leakage}
To see how far the two measurements can differ, we trained adversarial censoring networks~\cite{ganin2017dann,ozdenizci2020invariant}, the standard removal method, with reversal weight $\lambda$ on the dataset, preprocessing, and training schedule of~\cite{wang2025idremoval}, and measured every released feature both ways (Fig.~\ref{fig:audit}a and Table~\ref{tab:audit}). At $\lambda=\audBciAdvALam$ the task is kept (\audBciAdvABca{} BCA against \audBciUnBca), the network's own adversary reads \audBciAdvAOwn{} and new attackers recover \audBciAdvAFresh, so the two measurements nearly agree and little is removed. At $\lambda=\audBciAdvCLam$ the own adversary reads \audBciAdvCOwn, the level of guessing, yet new attackers still recover \audBciAdvCFresh, and task accuracy has fallen to \audBciAdvCBca, where guessing among four commands gives $25\%$. The same behaviour is known for adversarial removal in text representations~\cite{elazar2018adversarial} and is consistent with the limits of least-privilege learning~\cite{stadler2024least}.

\subsubsection{The command of the same model}
The commands of these four models identify \audBciCmdMin{} to \audBciCmdMax{} of trials, below every feature that we attacked in Table~\ref{tab:audit}, and need no retraining. On the matched PhysioNet protocol with 109 users (Table~\ref{tab:audit-physionet} in Appendix~\ref{app:tables}) adversarial censoring lowers what new attackers recover from \audPnUnFresh{} to \audPnAdvCFresh{} at its largest weight, where task accuracy has fallen from \audPnUnBca{} to \audPnAdvCBca, while the commands identify \audPnCmdMin{} to \audPnCmdMax{} of trials.

\subsubsection{Certified noise on the feature}
A feature release can also be given a formal guarantee by clipping it and adding noise. Fig.~\ref{fig:audit}b and c compare randomized response on the command with noisy releases of the decoder logits, of 16 principal components, and of the full feature at the same budget, each decoded by a receiver trained on the noisy release (Table~\ref{tab:cert} in Appendix~\ref{app:tables}). The pre-specified releases use the analytic Gaussian mechanism~\cite{balle2018gaussian}, which gives the weaker $(\epsilon, 10^{-5})$-LDP. At $\epsilon=4$ on PhysioNet the command keeps \certPnCmdFour{} BCA, the one-dimensional logit difference \certPnLogitFour, and the full feature \certPnFullFour. On BCI IV-2a the values are \certBciCmdFour, \certBciLogitFour, and \certBciFullFour. Because the Gaussian mechanism adds more noise than necessary in one to four dimensions, we added, after seeing these results, the most favourable release we could construct: Laplace noise on the logits, which gives the same pure $\epsilon$-LDP as the command. It narrows the gap without closing it. Over the four budgets the command stays \certPnLapGapMin{} to \certPnLapGapMax{} points ahead on PhysioNet and \certBciLapGapMin{} to \certBciLapGapMax{} points ahead on BCI IV-2a (\certLapGapP{} at every budget). A certified continuous release pays for every dimension, whereas a command needs noise on $K$ symbols only.

\subsection{What a command stream reveals}
\label{sec:res-streams}

\begin{table*}[t]
\centering
\footnotesize
\caption{User identification (\%) from a stream of $q$ hard commands, without abstention, on users held out from decoder training. The control replaces every command by the true cue (post hoc). Brackets: 95\% intervals over five groups or over subjects.}
\label{tab:streams}
\begin{tabular}{llccccc}
\toprule
 & & & True cues & \multicolumn{3}{c}{Predicted commands} \\
\cmidrule(lr){4-4}\cmidrule(lr){5-7}
Setting & Unit & Chance & $q=64$ & $q=1$ & $q=16$ & $q=64$ \\
\midrule
\streamRows
\bottomrule
\end{tabular}
\end{table*}

A single command is covered by the alphabet bound, whereas a stream is not. Table~\ref{tab:streams} reports how well the stream attacker of Section~\ref{sec:attackers} identifies a user from $q$ hard commands in the seven settings of Section~\ref{sec:settings}. With two commands the stream reveals little: 64 commands identify \pstPnBinCmd{} of users against \pstPnBinChance{} by chance. With four commands they identify \pstFcCvCmd{} on PhysioNet with the cross-validated EEGNet (chance \pstFcCvChance), \pstBciCmd{} across days on BCI IV-2a (chance \pstBciChance), and on the Stieger corpus \pstSdCmd{} within a session and \pstLsCmd{} in the later session (chance \meqChance). In every setting the 95\% interval lies above chance.

\subsubsection{The fingerprint is decoder error}
Users in these corpora do not intend different commands, because the cues are balanced, or nearly so, by design. Post hoc analyses, added after the confirmation of Section~\ref{sec:res-parity}, locate the source of the fingerprint. As a control we gave the attacker the true cue of every trial in place of the predicted command. Identification then stays at chance in every setting (Table~\ref{tab:streams}), at \pstSdCue{} and \pstLsCue{} on the Stieger corpus. What identifies a user is therefore how the decoder errs for that user: on the 103 unseen PhysioNet users the share of trials decoded as class 1 spans $30.95\%$ to $74.44\%$ although the cues are nearly balanced (Section~\ref{sec:res-heldout}). The fingerprint is also not confined to users whom the decoder serves badly. In the third of Stieger users with the highest decoder accuracy (\pstSdHighAcc{} on average in the same session and \pstLsHighAcc{} in the later one), 64 hard commands still identify \pstSdHighHard{} and \pstLsHighHard.

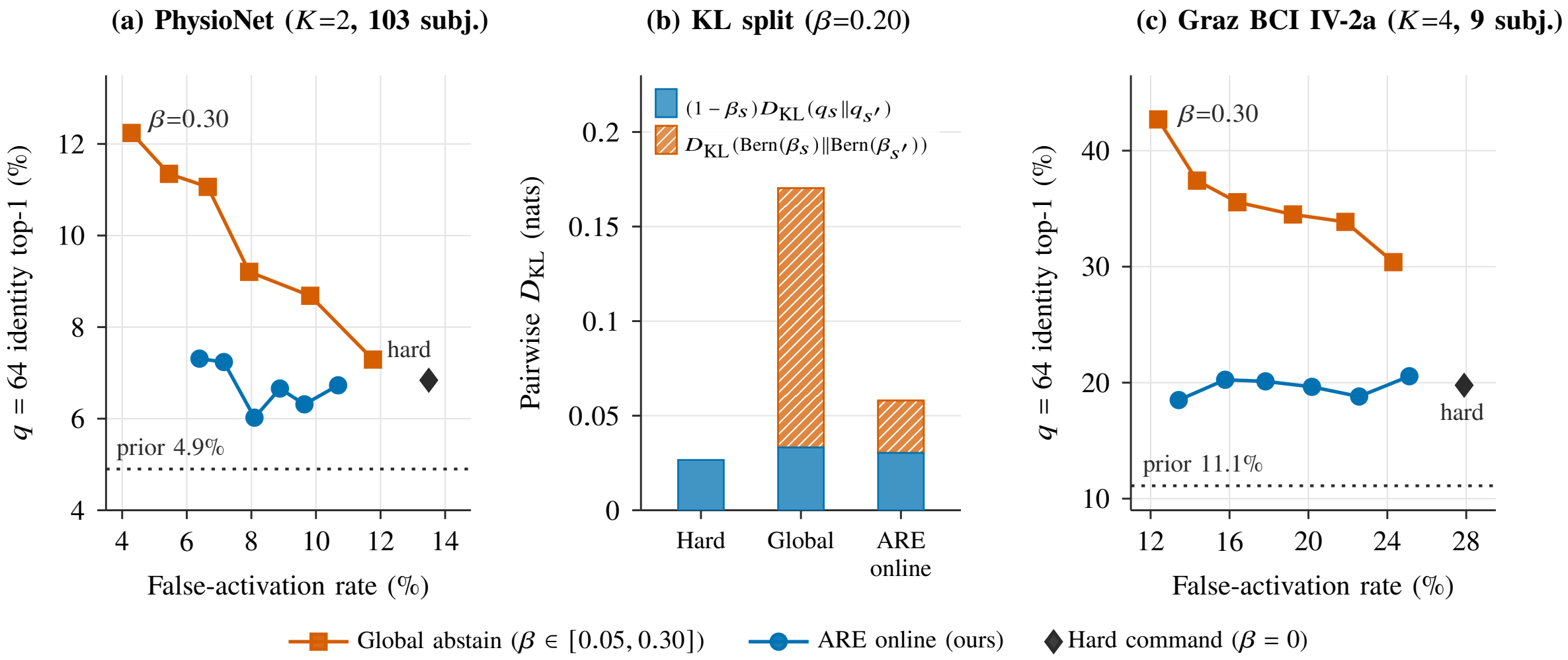
\begin{figure*}[t]
\centering
\begin{tikzpicture}
\begin{groupplot}[
  group style={group size=3 by 1,horizontal sep=1.70cm},
  nc/axis,
  height=4.35cm,
]

\nextgroupplot[
  title={(a) PhysioNet ($K{=}2$, 103 subj.)},
  width=3.65cm,
  xmin=3.5,xmax=14.8,
  ymin=4.0,ymax=13.5,
  xtick={4,6,8,10,12,14},
  ytick={4,6,8,10,12},
  xlabel={False-activation rate (\%)},
  ylabel={$q=64$ identity top-1 (\%)},
  legend to name=selLegend,
  legend columns=3,
  legend style={/tikz/every even column/.append style={column sep=10pt},
    font=\scriptsize,draw=none,fill=none},
]
\addplot[inkGrey,dotted,line width=0.8pt,forget plot] coordinates {(3.5,4.90) (14.8,4.90)};
\addplot[okVermillion,solid,mark=square*,mark options={fill=okVermillion}]
  table[x=far,y=q64]{\selPnGlobal};
\addlegendentry{Global abstain ($\beta \in [0.05, 0.30]$)}
\addplot[okBlue,solid,mark=*,mark options={fill=okBlue}]
  table[x=far,y=q64]{\selPnOnline};
\addlegendentry{ARE online (ours)}
\addplot[only marks,mark=diamond*,inkGrey,mark size=2.8pt,mark options={fill=inkGrey}]
  table[x=far,y=q64]{\selPnHard};
\addlegendentry{Hard command ($\beta=0$)}
\node[nc/annot,anchor=south west] at (axis cs:3.7,5.0) {prior 4.9\%};
\node[nc/annot,anchor=west] at (axis cs:4.7,12.5) {$\beta{=}0.30$};
\node[nc/annot,anchor=south east] at (axis cs:13.7,7.25) {hard};

\nextgroupplot[
  title={(b) KL split ($\beta{=}0.20$)},
  width=3.20cm,
  ybar stacked,
  bar width=13pt,
  xmin=0.4,xmax=3.6,
  ymin=0,ymax=0.23,
  xtick={1,2,3},
  xticklabels={Hard,Global,ARE\\online},
  x tick label style={align=center,font=\scriptsize},
  ytick={0,0.05,0.10,0.15,0.20},
  yticklabel style={/pgf/number format/fixed,/pgf/number format/precision=2},
  ylabel={Pairwise $D_{\mathrm{KL}}$ (nats)},
  legend style={at={(0.03,0.98)},anchor=north west,font=\tiny,inner sep=1pt},
  xmajorgrids=false,
]
\addplot[fill=okBlue!75,draw=okBlue,line width=0.5pt]
  table[x=pos,y=cmd]{\selKlDecomp};
\addlegendentry{$(1-\beta_s)D_{\mathrm{KL}}(q_s\|q_{s'})$}
\addplot[fill=okVermillion!75,draw=okVermillion,line width=0.5pt,
  postaction={pattern=north east lines,pattern color=white}]
  table[x=pos,y=abstain]{\selKlDecomp};
\addlegendentry{$D_{\mathrm{KL}}(\mathrm{Bern}(\beta_s)\|\mathrm{Bern}(\beta_{s'}))$ }

\nextgroupplot[
  title={(c) Graz BCI IV-2a ($K{=}4$, 9 subj.)},
  width=3.65cm,
  xmin=11.0,xmax=29.5,
  ymin=9.0,ymax=46.5,
  xtick={12,16,20,24,28},
  ytick={10,20,30,40},
  xlabel={False-activation rate (\%)},
  ylabel={$q=64$ identity top-1 (\%)},
]
\addplot[inkGrey,dotted,line width=0.8pt,forget plot] coordinates {(11.0,11.11) (29.5,11.11)};
\addplot[okVermillion,solid,mark=square*,mark options={fill=okVermillion}]
  table[x=far,y=q64]{\selBciGlobal};
\addplot[okBlue,solid,mark=*,mark options={fill=okBlue}]
  table[x=far,y=q64]{\selBciOnline};
\addplot[only marks,mark=diamond*,inkGrey,mark size=2.8pt,mark options={fill=inkGrey}]
  table[x=far,y=q64]{\selBciHard};
\node[nc/annot,anchor=south west] at (axis cs:11.4,11.5) {prior 11.1\%};
\node[nc/annot,anchor=west] at (axis cs:13.2,43.0) {$\beta{=}0.30$};
\node[nc/annot,anchor=north] at (axis cs:27.8,18.6) {hard};

\end{groupplot}
\node[anchor=north] at ($(group c1r1.south)!0.5!(group c3r1.south) + (0,-0.95cm)$)
  {\pgfplotslegendfromname{selLegend}};
\end{tikzpicture}
\caption{Abstention-Rate Equalization ($\beta \in [0.05, 0.30]$). (a) PhysioNet binary ($K=2$, 103 subjects) FAR versus $q=64$ identity. (b) Exact KL split at $\beta=0.20$ (Proposition~\ref{prop:kl-decomp}). (c) Graz BCI IV-2a ($K=4$, 9 LOSO subjects). Points are means, and Table~\ref{tab:selective} gives 95\% intervals at $\beta=0.20$.}
\label{fig:selective}
\end{figure*}

\begin{table*}[t]
\centering
\scriptsize
\setlength{\tabcolsep}{4.2pt}
\caption{Selective release at $\beta=0.20$ on subjects held out from decoder training (deterministic ties, $\DKL^{\mathrm{abs}}$ in nats). Brackets: 95\% intervals over five subject groups, or over subjects in the 50-subject and 9-subject settings.}
\label{tab:selective}
\begin{tabular}{llccccccc}
\toprule
Setting & Release rule & Abst.\ (\%) & Std & FAR (\%) & $c_{10}$ & $\DKL^{\mathrm{abs}}$ & ID $q{=}1$ (\%) & ID $q{=}64$ (\%) \\
\midrule
\selectiveRows
\bottomrule
\end{tabular}
\end{table*}

\begin{table*}[t]
\centering
\scriptsize
\setlength{\tabcolsep}{4.2pt}
\caption{Paired differences in 64-command identity top-1 at $\beta=0.20$ (percentage points, 95\% intervals). Tests are paired $t$-tests over the five groups or sign-flip tests over subjects.}
\label{tab:selective-paired}
\begin{tabular}{llcrcrcr}
\toprule
 & & Abstention KL & \multicolumn{2}{c}{Global minus hard (leak)} & \multicolumn{2}{c}{ARE minus global (fix)} & FAR, ARE \\
\cmidrule(lr){4-5}\cmidrule(lr){6-7}
Setting & Unit & of global rule & Difference & $p$ & Difference & $p$ & minus global \\
\midrule
\selectivePairedRows
\bottomrule
\end{tabular}
\end{table*}

\subsubsection{Stream length and command habits}
The binary alphabet bound reaches $100\%$ by $q=5$ commands. Under balanced motor imagery, a frequency-based maximum-likelihood attacker on 400 resampled held-out blocks per user rises slowly from $5.23\%$ at $q=1$ to $6.96\%$ at $q=64$ (95\% CI $5.55\%$ to $8.37\%$, uniform prior $4.90\%$, group range $5.38\%$ to $8.19\%$ with one group decreasing, deterministic-tie replication $6.84\%$, Fig.~\ref{fig:heldout}b). On the exploratory four-class PhysioNet split (25 subjects, prior $4.00\%$), sequence accuracy climbs faster from $4.98\%$ to $12.72\%$. To stress-test realistic deployment habits, Fig.~\ref{fig:heldout}c assigns each user a fixed personal command bias $P(Y=1 \mid S=s) \sim \mathrm{Uniform}(0.5-\delta, 0.5+\delta)$ while preserving their empirical class-conditional accuracy. Without LDP, $q=64$ identification rises steadily from $6.92\%$ ($\delta=0$) to $10.02\%$ ($\delta=0.2$), $13.01\%$ ($\delta=0.3$), and $15.70\%$ ($\delta=0.4$). Mild LDP ($\epsilon=4$, $85.1\%$ BCA) leaves $\delta=0.4$ leakage essentially unchanged ($15.69\%$), whereas $\epsilon=2$ ($77.7\%$ BCA) reduces it to $14.52\%$ and $\epsilon=1$ ($66.8\%$ BCA) reduces it to $11.61\%$. Unrandomized command streams therefore provide no continuous-operation privacy guarantee when users have distinct command habits.

\subsection{Abstention-Rate Equalization}
\label{sec:res-selective}

Fig.~\ref{fig:selective} and Tables~\ref{tab:selective} and~\ref{tab:selective-paired} evaluate Proposition~\ref{prop:kl-decomp} and ARE in the five PhysioNet and BCI IV-2a settings of Section~\ref{sec:settings}, with deterministic tie breaking. The message alphabet has $K+1$ states. For the cross-validated four-class setting the release protocol and the primary comparison were fixed before any release rule was evaluated.

\subsubsection{Abstention buys safety}
At $\beta=0.20$ a global confidence threshold lowers the false-activation rate in every setting (Table~\ref{tab:selective}): from \selPnBinFarHard{} to \selPnBinFarGlob{} on PhysioNet binary, from \selFcCvFarHard{} to \selFcCvFarGlob{} (cross-validated EEGNet), \selFcAFarHard{} to \selFcAFarGlob{} (AGTCNet) and \selFcEFarHard{} to \selFcEFarGlob{} (EEGNet) on PhysioNet four-class, and from \selBciFarHard{} to \selBciFarGlob{} on BCI IV-2a, where the rate falls for all \selBciFarDown{} subjects (\selBciFarPrel). The relative reduction ranges from \selFarCutMin{} to \selFarCutMax.

\subsubsection{A global threshold can leak identity}
On PhysioNet binary the global rule spreads abstention rates across users (std $0.140$) and adds $0.1371$ nats of abstention-rate KL, which is $80.5\%$ of the total pairwise KL of $0.1703$, with Proposition~\ref{prop:kl-decomp} holding to $<10^{-15}$. Identity over 64 commands rises from $6.84\%$ to $11.06\%$ (\selPnBinGhDiff{} points, \selPnBinGhPrel, Table~\ref{tab:selective-paired}). The same happens with EEGNet on four-class PhysioNet, both in the cross-validation on all subjects (\selFcCvGhDiff{} points, \selFcCvGhPrel) and on the 50 held-out subjects (\selFcEGhDiff{} points, \selFcEGhPrel), and, less certainly with nine subjects, on BCI IV-2a (\selBciGhDiff{} points, \selBciGhPrel). It does not happen with AGTCNet on four-class PhysioNet (\selFcAGhDiff{} points, \selFcAGhPrel): on the same 50 subjects its abstention rates differ much less between users than those of EEGNet (abstention-rate KL of \selFcAKlGlob{} against \selFcEKlGlob{} nats).

\subsubsection{Equalization removes the leak where one exists}
The causal online rule reaches the target abstention rate with a far smaller spread across users and cuts the abstention-rate KL by a factor of \selKlCutMin{} to \selKlCutMax. Identity over 64 commands falls by $5.04$ points on PhysioNet binary (95\% CI \selPnBinOgCi, \selPnBinOgPrel). In the cross-validated four-class test it falls by $9.36$ points (95\% CI \selFcCvOgCi, \selFcCvOgPrel{} for the primary comparison over five groups, and $p \le \selFcCvPmax$ at every target from $0.05$ to $0.30$, with \selFcCvSubjDown{} of 105 subjects improving). It falls by $9.21$ points with EEGNet on the 50 held-out subjects (95\% CI \selFcEOgCi, \selFcEOgPrel, and $p \le \selFcEPmax$ at every target from $0.10$ to $0.30$) and by $15.44$ points on BCI IV-2a (95\% CI \selBciOgCi, \selBciOgPrel, with \selBciOgDown{} of 9 subjects improving). In all four cases identity returns to the level of the hard command. With AGTCNet on four-class PhysioNet, where the global rule did not leak, equalization makes no significant difference (\selFcAOgDiff{} points, \selFcAOgPrel). This is the pattern that Proposition~\ref{prop:kl-decomp} predicts: the gain follows the abstention-rate divergence that a global threshold creates. Equalization removes only the abstention channel. The command channel remains: with the cross-validated EEGNet, the hard command alone identifies \selFcCvIdHard{} of users over 64 commands against a prior of $4.76\%$, because predicted-command frequencies differ between users. This is the stream fingerprint of Section~\ref{sec:res-streams}, and Section~\ref{sec:res-parity} turns to it.

\subsubsection{Cost and causal tracking}
Equalization returns a small part of the safety gain in the two grouped settings, because abstentions are no longer concentrated on the least reliable users. On PhysioNet binary the false-activation rate is \selPnBinFarOnl{} instead of \selPnBinFarGlob{} (\selPnBinFarOgDiff{} points, 95\% CI \selPnBinFarOgCi, \selPnBinFarOgPrel), still $40.0\%$ below the hard command. In the cross-validated four-class test it is \selFcCvFarOnl{} instead of \selFcCvFarGlob{} (\selFcCvFarOgDiff{} points, \selFcCvFarOgPrel). In the other settings the difference is not significant (Table~\ref{tab:selective-paired}). Adapting online also matters: on PhysioNet binary, confidence drift pushes a static threshold fitted on the enrolment run to $23.7\%$ abstention (std $0.145$) against a target of $20.0\%$, whereas the Robbins-Monro update tracks $20.3\%$ with less than half the spread ($0.064$) and no lookahead.

\subsection{Message-Distribution Equalization}
\label{sec:res-parity}

\begin{figure*}[t]
\centering
\begin{tikzpicture}
\begin{groupplot}[
  group style={group size=3 by 1,horizontal sep=1.05cm},
  nc/axis,
  height=4.35cm,
]

\nextgroupplot[
  title={(a) Stieger, same session},
  width=3.5cm,
  xmin=-3,xmax=56,
  ymin=0,ymax=66,
  xtick={0,10,...,50},
  ytick={0,20,40,60},
  xlabel={Abstention rate (\%)},
  ylabel={$q=64$ identity top-1 (\%)},
  legend to name=meqLegend,
  legend columns=3,
  legend style={/tikz/every even column/.append style={column sep=9pt},
    font=\scriptsize,draw=none,fill=none},
]
\addplot[inkGrey,dotted,line width=0.8pt,forget plot] coordinates {(-3,\meqChancePlot) (56,\meqChancePlot)};
\addplot[okBlue,solid,mark=*,mark size=1.6pt,mark options={fill=okBlue}]
  table[x=sAbst,y=sId]{\meqSdFrontier};
\addlegendentry{ARE}
\addplot[okGreen,solid,mark=triangle*,mark size=2.0pt,mark options={fill=okGreen}]
  table[x=mAbst,y=mId]{\meqSdFrontier};
\addlegendentry{MDE (ours)}
\addplot[only marks,mark=diamond*,inkGrey,mark size=2.8pt,mark options={fill=inkGrey}]
  table[x=abst,y=id]{\meqSdHard};
\addlegendentry{Hard command}
\addplot[only marks,mark=*,mark size=2.9pt,mark options={fill=okBlue,draw=inkGrey,line width=0.6pt},forget plot]
  table[x=sAbst,y=sId]{\meqSdPrimary};
\addplot[only marks,mark=triangle*,mark size=3.5pt,mark options={fill=okGreen,draw=inkGrey,line width=0.6pt},forget plot]
  table[x=mAbst,y=mId]{\meqSdPrimary};
\node[nc/annot,anchor=south west] at (axis cs:-1.5,\meqChancePlot) {chance};
\node[nc/annot,anchor=south west] at (axis cs:30.5,45.5) {$\beta{=}0.20$};

\nextgroupplot[
  title={(b) Stieger, later session},
  width=3.5cm,
  xmin=-3,xmax=56,
  ymin=0,ymax=38.5,
  xtick={0,10,...,50},
  ytick={0,10,20,30},
  xlabel={Abstention rate (\%)},
]
\addplot[inkGrey,dotted,line width=0.8pt,forget plot] coordinates {(-3,\meqChancePlot) (56,\meqChancePlot)};
\addplot[okBlue,solid,mark=*,mark size=1.6pt,mark options={fill=okBlue}]
  table[x=sAbst,y=sId]{\meqLsFrontier};
\addplot[okGreen,solid,mark=triangle*,mark size=2.0pt,mark options={fill=okGreen}]
  table[x=mAbst,y=mId]{\meqLsFrontier};
\addplot[only marks,mark=diamond*,inkGrey,mark size=2.8pt,mark options={fill=inkGrey}]
  table[x=abst,y=id]{\meqLsHard};
\addplot[only marks,mark=*,mark size=2.9pt,mark options={fill=okBlue,draw=inkGrey,line width=0.6pt}]
  table[x=sAbst,y=sId]{\meqLsPrimary};
\addplot[only marks,mark=triangle*,mark size=3.5pt,mark options={fill=okGreen,draw=inkGrey,line width=0.6pt}]
  table[x=mAbst,y=mId]{\meqLsPrimary};
\node[nc/annot,anchor=south west] at (axis cs:-1.5,\meqChancePlot) {chance};

\nextgroupplot[
  title={(c) MDE minus ARE},
  width=3.2cm,
  xshift=2.65cm,
  xmin=-26,xmax=9,
  ymin=0.4,ymax=7.6,
  xtick={-20,-10,0},
  ytick={1,...,7},
  yticklabels/.expand once=\meqForestTicks,
  y tick label style={font=\scriptsize},
  xlabel={Change in identity top-1 (points)},
  ymajorgrids=false,
  legend to name=meqForestLegend,
  legend columns=2,
  legend style={/tikz/every even column/.append style={column sep=9pt},
    font=\scriptsize,draw=none,fill=none},
  error bars/x dir=both,error bars/x explicit,
]
\addplot[inkGrey,line width=0.55pt,forget plot] coordinates {(0,0.4) (0,7.6)};
\addplot[midGrey,densely dashed,line width=0.5pt,forget plot] coordinates {(-26,2.5) (9,2.5)};
\addplot[only marks,mark=o,inkGrey,mark size=2.4pt,line width=0.9pt]
  table[x=diff,y=pos,x error minus=minus,x error plus=plus]{\meqForestOld};
\addlegendentry{First evaluation}
\addplot[only marks,mark=*,okGreen,mark size=2.6pt,mark options={fill=okGreen}]
  table[x=diff,y=pos,x error minus=minus,x error plus=plus]{\meqForestNew};
\addlegendentry{New corpus, fixed protocol}

\end{groupplot}
\node[anchor=north] at ($(group c1r1.south)!0.5!(group c2r1.south) + (0,-1.05cm)$)
  {\pgfplotslegendfromname{meqLegend}};
\node[anchor=north] at ($(group c3r1.south) + (-1.2cm,-1.05cm)$)
  {\pgfplotslegendfromname{meqForestLegend}};
\end{tikzpicture}
\caption{Message-Distribution Equalization (MDE) versus Abstention-Rate Equalization (ARE). (a, b) Identity over 64 commands against abstention rate on the Stieger corpus for targets $\beta$ from $0.05$ to $0.45$ (large markers: $\beta=0.20$). (c) MDE minus ARE at $\beta=0.20$ with 95\% intervals (Table~\ref{tab:parity}).}
\label{fig:parity}
\end{figure*}
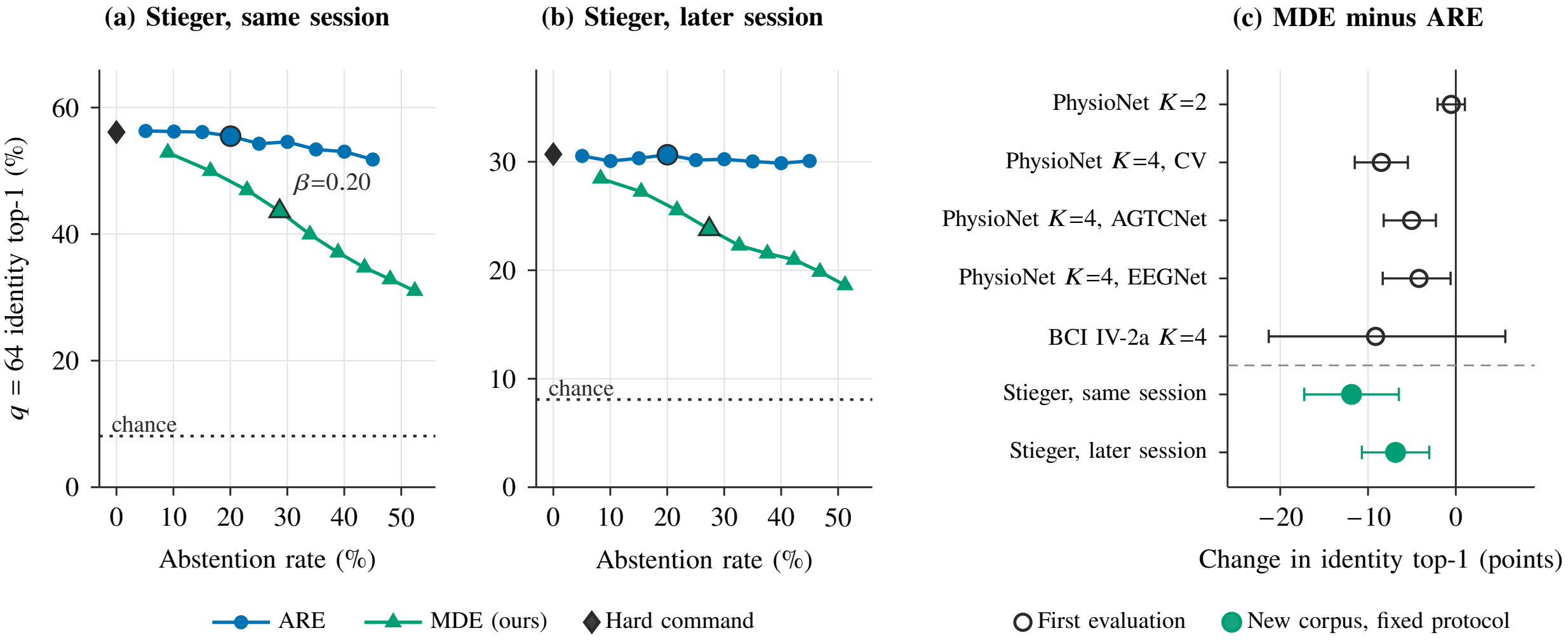

\begin{table*}[t]
\centering
\scriptsize
\setlength{\tabcolsep}{4.2pt}
\caption{MDE versus ARE at $\beta=0.20$ on subjects held out from decoder training. Differences are in percentage points with 95\% intervals, using paired $t$-tests over five groups or sign-flip tests over subjects.}
\label{tab:parity}
\begin{tabular}{llcccccccr}
\toprule
 & & \multicolumn{2}{c}{Abstention (\%)} & \multicolumn{2}{c}{FAR (\%)} & \multicolumn{2}{c}{ID $q{=}64$ (\%)} & MDE minus & \\
\cmidrule(lr){3-4}\cmidrule(lr){5-6}\cmidrule(lr){7-8}
Setting & Unit & ARE & MDE & ARE & MDE & ARE & MDE & ARE (ID) & $p$ \\
\midrule
\parityRows
\bottomrule
\end{tabular}
\end{table*}

Table~\ref{tab:parity} and Fig.~\ref{fig:parity} compare MDE (Section~\ref{sec:parity-method}) with ARE at the same target $\beta=0.20$. We first evaluated MDE on the five settings of Table~\ref{tab:selective}. Identity over 64 commands fell in every four-class setting: from \meqFcCvIdScalar{} to \meqFcCvIdMeq{} with the cross-validated EEGNet (\meqFcCvPrel), from \meqFcAIdScalar{} to \meqFcAIdMeq{} and from \meqFcEIdScalar{} to \meqFcEIdMeq{} on the 50 held-out subjects (\meqFcAPrel{} and \meqFcEPrel), and from \meqBciIdScalar{} to \meqBciIdMeq{} on BCI IV-2a, where nine subjects do not suffice for significance (\meqBciPrel). The binary setting did not change (\meqPnBinPrel): with two commands and an identification that is already low, there is little to equalize. These predictions had already been used to study ARE, so we treated the outcome as a hypothesis and tested it on new data.

\subsubsection{Confirmation on a new corpus}
The Stieger corpus had not been loaded in this project before, and its decoders and streams are those of Section~\ref{sec:settings}. Each device fits its thresholds on the enrolment half of the user's first session and then runs on the second half. Identity over 64 commands falls from \meqSdIdScalar{} under ARE to \meqSdIdMeq{} under MDE (\meqSdDiff{} points, 95\% CI \meqSdCi, \meqSdPrel, chance \meqChance), and \meqSdSubjDown{} of the 62 users improve (\meqSdSubjPrel). When the same thresholds are carried into the second session, a median of \meqGapMedian{} days later, identity falls from \meqLsIdScalar{} to \meqLsIdMeq{} (\meqLsDiff{} points, 95\% CI \meqLsCi, \meqLsPrel). False activations fall as well, from \meqSdFarScalar{} to \meqSdFarMeq{} in the same session (\meqSdFarPrel) and from \meqLsFarScalar{} to \meqLsFarMeq{} in the later one (\meqLsFarPrel). The corpus also replicates ARE: against a global threshold it lowers identity over 64 commands by \meqSdSgDiff{} points (\meqSdSgPrel).

\subsubsection{Cost and controls}
The price is abstention. For \meqSdDeficient{} of users the decoder predicts at least one command too rarely to fill its share, so MDE abstains on \meqSdAbstMeq{} of trials instead of $20.0\%$, and the rate now varies between users (standard deviation \meqSdAbstStdMeq{} against \meqSdAbstStdScalar). More abstention alone does not explain the gain. Over targets from $0.05$ to $0.45$ ARE stays between \meqSdScalarLo{} and \meqSdScalarHi{} identification, while MDE moves from \meqSdMeqHi{} down to \meqSdMeqLo{} (Fig.~\ref{fig:parity}a). Read at the abstention rate of MDE, ARE still identifies \meqSdMatchScalar{} of users (\meqSdMatchPrel) and has a higher false-activation rate (\meqSdMatchFarScalar{} against \meqSdFarMeq, \meqSdMatchFarPrel). The result does not rest on where the attacker enrols either. An attacker who enrols on the deployed stream itself identifies more users under both rules, \meqSdStreamScalar{} under ARE against \meqSdStreamMeq{} under MDE (\meqSdStreamPrel), and a first-order Markov attacker on 16 consecutive commands does no better than a memoryless one (\meqSdOrdMarkov{} against \meqSdOrdUni). Table~\ref{tab:parity-analyses} in Appendix~\ref{app:tables} lists every analysis named in the protocol.

MDE narrows the command channel without closing it. The pairwise command divergence falls from \meqSdKlCmdScalar{} to \meqSdKlCmdMeq{} nats, yet identification remains well above chance, because a command that the decoder rarely predicts for a user cannot be made common by withholding the others (Proposition~\ref{prop:thinning}).

\subsubsection{Post hoc analyses}
Besides the control of Section~\ref{sec:res-streams}, two analyses were added after this outcome and are not part of the protocol. The first asks what the added abstention removes. In the same session MDE withholds more trials than ARE, and most of them are wrong commands: wrong commands fall from \meqSdFarScalar{} to \meqSdFarMeq{} of all trials and correct commands from \pstSdOkScalar{} to \pstSdOkMeq{} (\pstSdOkPrel). In the later session wrong commands fall from \meqLsFarScalar{} to \meqLsFarMeq{} and correct commands from \pstLsOkScalar{} to \pstLsOkMeq{} (\pstLsOkPrel). The second asks who benefits. We split the 62 users into thirds by the accuracy of the decoder on their own stream. In the same session identification falls in every third, from \pstSdLowScalar{} to \pstSdLowMeq{} in the lowest (mean accuracy \pstSdLowAcc, \pstSdLowPrel) and from \pstSdHighScalar{} to \pstSdHighMeq{} in the highest (\pstSdHighAcc, \pstSdHighPrel). In the later session the fall is significant in the highest third only, from \pstLsHighScalar{} to \pstLsHighMeq{} (\pstLsHighPrel), against \pstLsLowScalar{} to \pstLsLowMeq{} in the lowest (\pstLsLowPrel). The gain is therefore not confined to users whom the decoder serves badly, although its correlation with accuracy is not significant (Spearman $\rho=\pstSdRhoGain$, \pstSdRhoGainPrel, and $\rho=\pstLsRhoGain$, \pstLsRhoGainPrel).

\subsection{On-device computational footprint}
\label{sec:res-compute}

Because finite-command release requires decoding before the wireless link, Table~\ref{tab:resources} benchmarks causal fourth-order Butterworth bandpass filtering (4 to 40 Hz) plus single-thread 32-bit floating-point (FP32) PyTorch inference on a laptop CPU (Intel Core i5-13420H, median over 100 trials). Both compact EEGNet decoders execute end-to-end in $0.87$ to $2.60$ ms per epoch, under $0.07\%$ of a 2 to 4 s EEG window, with $4.48$ to $13.07$ KiB of weights. Static parameter accounting for the binary AGTCNet gives 83,923 parameters ($327.8$ KiB FP32) and one $9.47$ MiB dense graph-attention tensor, indicating suitability for an embedded-Linux wearable hub rather than a small microcontroller. Critically, the entire signal path from electrodes to local decoding must reside inside the trusted transmitter; streaming raw EEG over Bluetooth to an untrusted host would recreate the exact exposure that finite-command release removes.

\begin{table*}[t]
\centering
\footnotesize
\caption{Measured single-thread CPU preprocessing and inference latency (median over 100 trials) and parameter storage inside the trusted local transmitter.}
\label{tab:resources}
\begin{tabular}{lccccc}
\toprule
Decoder and epoch & Parameters & FP32 weights & Causal filter & Forward pass & End-to-end \\
\midrule
EEGNet (64 ch, 2 s at 128 Hz) & 1,146 & 4.48 KiB & 0.27 ms & 0.59 ms & 0.87 ms \\
EEGNet (64 ch, 4 s at 160 Hz) & 3,346 & 13.07 KiB & 0.52 ms & 2.11 ms & 2.60 ms \\
AGTCNet (64 ch, 4 s at 160 Hz, static)$^{\mathrm{a}}$ & 83,923 & 327.8 KiB & 0.52 ms & unmeasured & unmeasured \\
\bottomrule
\end{tabular}

\smallskip
\raggedright\footnotesize $^{\mathrm{a}}$Static source accounting; one dense graph-attention tensor ($1\times303\times64\times64\times2$ FP32) requires $9.47$ MiB. Embedded battery energy and microcontroller RAM were not measured.
\end{table*}

\section{Discussion}
\label{sec:discussion}

\subsection{What finite-command release buys}
Perturbation and representation-removal defenses try to suppress biometric cues while keeping a continuous EEG or feature object on the wire. Command-only release instead removes that reusable object whenever the remote actuator only needs a discrete command. Corollary~\ref{cor:compose} makes this comparison independent of any implementation: the command of a model never leaks more than the feature it is computed from, so feature removal and finite-command release are complementary rather than competing. The audit adds two cautions for defenses that keep the feature. An adversary that is trained with the network can read the level of guessing while new attackers recover about half of the identities from the same feature, so an identity accuracy reported by a network's own classifier, as for ID-RemovalNet, is not an attack accuracy. Moreover, a certified feature release keeps less accuracy than a certified command at every budget we tested. Continuous releases are therefore justified only when remote signal inspection or uncommissioned downstream tasks are genuinely required (Table~\ref{tab:capability}).

\subsection{What the command stream still reveals}
Finite-command release is not anonymity. A decoder errs differently for each person, and over a stream these errors add up: 64 four-class commands identify \pstFourMin{} to \pstFourMax{} of users in our settings, where the true cues identify none above chance. The single-release bound cannot show this, because it is exhausted after a few commands, so streams have to be measured. The fingerprint is weak for two commands and still present for the users whom the decoder serves best, so within the accuracy range of the decoders studied here it does not go away.

\subsection{What equalization buys}
Adding an abstention symbol makes a command-only BCI far safer under asymmetric error costs, cutting false activations by \selFarCutMin{} to \selFarCutMax. Yet Proposition~\ref{prop:kl-decomp} shows that a global confidence threshold opens an abstention-rate side channel whenever users abstain at different rates, and it raises sequence identification significantly in three of our five settings and by a large but not significant margin in a fourth. Equalizing per-user abstention rates locally via ARE cuts the abstention-rate divergence by a factor of about 4 to 180 with $O(1)$ state and zero retraining, and returns sequence identification to the level of the hard command. The effect is significant on PhysioNet in the binary task and, with EEGNet decoders, in the four-class task. With nine subjects it is large but not significant on BCI IV-2a, and where the global rule did not leak, equalization is neutral. The price can be part of the safety gain, because abstentions are no longer concentrated on the least reliable users: on PhysioNet binary the false-activation rate is $8.10\%$ instead of $6.65\%$.

Equal abstention rates leave the commands themselves, and MDE addresses them. Its release is the closest to a common target that abstention can reach, it lowered identification on a corpus that played no part in its design, and ARE did not match it at any abstention rate. It does not make users indistinguishable: a command that a decoder rarely predicts for a user cannot be made common by withholding others, so identification stays well above chance and abstention rises. Closing the remaining gap needs decoders whose predictions are better balanced across users, or randomized commands.

\subsection{Limitations}
All three datasets are offline motor-imagery recordings with balanced cues and subject-independent decoders; stream fingerprints and equalization gains may differ for other BCI paradigms, user-driven command habits (which our stress test suggests add leakage), or after per-user calibration. Formal certificates cover single releases, whereas stream privacy is evaluated against finite attack suites that cannot bound every possible adversary. Even after MDE, multi-trial identification remains well above chance and abstention rises from $20\%$ to \meqLsAbstMeq{} to \meqSdAbstMeq. ID-RemovalNet is assessed from published metrics because its code is unavailable, and analyses marked post hoc were added after the pre-specified confirmation.

\section{Conclusion}
\label{sec:conclusion}

When a brain-computer interface actuator requires only discrete commands, decoding on the trusted device and restricting transmission to a finite command alphabet removes most single-trial biometric exposure relative to feature streaming, composes monotonically with any feature-level defense, and admits an explicit prior-aware single-release bound. Finite-command release does not confer anonymity, however: across repeated trials, subject-specific decoder errors accumulate into a measurable stream fingerprint, and adding safety abstention with a global confidence threshold introduces a secondary abstention-rate side channel. Two causal on-device thresholding rules mitigate both leakage sources without labels, decoder retraining, or transmitted side information. Abstention-Rate Equalization eliminates the abstention-rate divergence across users, while Message-Distribution Equalization adapts one threshold per command to attain the closest feasible release distribution to a common public target under abstention alone, lowering 64-command identification by \meqSdDiff{} percentage points within a session and \meqLsDiff{} percentage points across sessions in a pre-specified evaluation on an unseen corpus, at the cost of higher abstention and with residual identification remaining above chance. Finite-command release equipped with ARE and MDE therefore provides a practical, reproducible data-minimization baseline against which richer wireless EEG transmission and privacy mechanisms should be evaluated.

\section*{Declarations}

\paragraph{Funding}
This research did not receive any specific grant from funding agencies in the public, commercial, or not-for-profit sectors.

\paragraph{Competing interests}
The author declares no known competing financial interests or personal relationships that could have appeared to influence the work reported in this paper.

\paragraph{Ethics}
This study uses only public, de-identified EEG datasets (PhysioNet EEGMMIDB under ODC-BY 1.0, Graz BCI Competition IV-2a, and the corpus of Stieger et al.\ under CC BY 4.0), and no new human-subject data were collected. Identity labels are used solely to audit biometric leakage. Local decoding shifts trust onto the wearable transmitter, consequential physical actuators still require user confirmation and safety interlocks, and these offline evaluations support no clinical claim.

\paragraph{Data and code availability}
The three EEG datasets are public~\cite{schalk2009eegmmidb,tangermann2012bci4,stieger2021continuous}. The code, data-generation scripts, and SHA-256 provenance manifests are available from the author (D.~Padhya) on reasonable request.

\section*{Declaration of generative AI and AI-assisted technologies in the manuscript preparation process}
During the preparation of this work the author used a large language model (LLM) to assist with the experimental analysis, interpretation of results, and drafting of the manuscript. The author reviewed and edited the content generated by AI and takes full responsibility for the final content of the manuscript.

\bibliographystyle{IEEEtran}
\bibliography{references}

\appendices
\setcounter{dbltopnumber}{6}
\setcounter{totalnumber}{8}
\renewcommand{\dbltopfraction}{0.92}
\renewcommand{\textfraction}{0.05}

\section{Proofs}
\label{app:proofs}

\begin{IEEEproof}[Proof of Proposition~\ref{prop:alphabet}]
For a channel $A \to B$ with $S \to A \to B$, conditional independence gives $P(S=s, B=b) = \sum_a P(S=s, A=a) P(B=b \mid A=a)$. Setting $\pi_a = \max_s P(S=s, A=a)$ implies $\max_s P(S=s, B=b) \le \sum_a \pi_a P(B=b \mid A=a)$, and summing over $b$ yields $\Pg(S \mid B) \le \Pg(S \mid A)$. Applying this to $M \to Z$ and $Z \to R$ gives the data-processing chain. Finally, $P(S=s, M=m) \le P(S=s) \le \pmax$ for every $m \in \Mset$, so $\Pg(S \mid M) \le |\Mset|\pmax$, and any probability is at most $1$.
\end{IEEEproof}

\begin{IEEEproof}[Proof of Corollary~\ref{cor:compose}]
The receiver would compute $g(V)$, and the transmitter computes the same function of the same $V$, so the commands coincide. Since $M_V$ is a function of $V$, $S \to V \to M_V$ is a Markov chain, and the data-processing step in the proof of Proposition~\ref{prop:alphabet}, with integrals in place of sums for a continuous $V$, gives $\Pg(S \mid M_V) \le \Pg(S \mid V)$. Its last step with $|\Mset| = K$ gives $\Pg(S \mid M_V) \le K\pmax$. Local differential privacy is preserved by post-processing.
\end{IEEEproof}

\begin{IEEEproof}[Proof of Proposition~\ref{prop:ldp}]
By Proposition~\ref{prop:alphabet} it suffices to bound $\Pg(S \mid Z)$. Fix $z$ and let $s^\star$ maximize $P(S=s \mid Z=z)$ over $s$. Since $P(z \mid s) \ge e^{-\epsilon} P(z \mid s^\star)$ for all $s$, Bayes' rule gives
\begin{align*}
P(S=s^\star \mid Z=z)
&= \frac{P(s^\star)P(z \mid s^\star)}{\sum_s P(s)P(z \mid s)} \\
&\le \frac{e^\epsilon P(s^\star)}{1 + (e^\epsilon - 1)P(s^\star)}.
\end{align*}
Since $x \mapsto e^\epsilon x / (1 + (e^\epsilon - 1)x)$ is non-decreasing on $[0,1]$ for $\epsilon \ge 0$, substituting $P(s^\star) \le \pmax$ yields a bound independent of $z$. Averaging over $P(Z=z)$ preserves it, and $Z \to R$ is post-processing.
\end{IEEEproof}

\begin{IEEEproof}[Proof of Proposition~\ref{prop:kl-decomp}]
Under selective release, $P_s(\perp) = \beta_s$ and $P_s(c) = (1 - \beta_s) q_s(c)$ for $c \in \{0,\ldots,K-1\}$, with $\sum_{c=0}^{K-1} q_s(c) = 1$. Expanding directly:
\begin{align*}
&\DKL\!\big(P_s(M) \,\|\, P_{s'}(M)\big) \\
&\quad= \beta_s \log \frac{\beta_s}{\beta_{s'}} \\
&\qquad + \sum_{c=0}^{K-1} (1-\beta_s) q_s(c) \log \frac{(1-\beta_s) q_s(c)}{(1-\beta_{s'}) q_{s'}(c)} \\
&\quad= \beta_s \log \frac{\beta_s}{\beta_{s'}} + (1-\beta_s) \log \frac{1-\beta_s}{1-\beta_{s'}} \\
&\qquad + (1-\beta_s)\sum_{c=0}^{K-1} q_s(c) \log \frac{q_s(c)}{q_{s'}(c)} \\
&\quad= \DKL\!\big(\Bern(\beta_s) \,\|\, \Bern(\beta_{s'})\big) \\
&\qquad + (1-\beta_s)\,\DKL\!\big(q_s \,\|\, q_{s'}\big).
\end{align*}
By Gibbs' inequality, $\DKL(\Bern(\beta_s) \| \Bern(\beta_{s'})) \ge 0$ with equality if and only if $\beta_s = \beta_{s'}$.
\end{IEEEproof}

\begin{IEEEproof}[Proof of Proposition~\ref{prop:thinning}]
Write $r = r_s$ and let $\mathcal{Q} = \{P : P(c) \le r(c) \text{ for all } c\}$ be the distributions on $\Mset$ that abstention can reach. Thresholding the confidence within each command, with randomization on ties, reaches each of them. The function $g(\lambda) = \sum_c \min\{r(c), \lambda\mu(c)\} + \lambda\beta$ is continuous and strictly increasing with $g(0)=0$, $g(1) \le 1$, and $g(\lambda) \to \infty$, so $g(\lambda)=1$ has a unique root $\lambda_s \ge 1$, and $\lambda_s = 1$ exactly when $r(c) \ge \mu(c)$ for all $c$. Hence $P^\star$ of \eqref{eq:thinning} is a distribution in $\mathcal{Q}$, and $P^\star = \mu$ in that case only.

Let $F(P) = \DKL(P \,\|\, \mu)$, which is strictly convex, and call a command \emph{clipped} if $r(c) < \lambda_s\mu(c)$. For any $P \in \mathcal{Q}$, since $\sum_m (P(m) - P^\star(m)) = 0$,
\begin{align*}
&\langle \nabla F(P^\star), P - P^\star \rangle \\
&\quad= \sum_{m \in \Mset} \log\frac{P^\star(m)}{\lambda_s\mu(m)}\,\big(P(m) - P^\star(m)\big) \\
&\quad= \sum_{c\ \mathrm{clipped}} \log\frac{r(c)}{\lambda_s\mu(c)}\,\big(P(c) - r(c)\big) \;\ge\; 0,
\end{align*}
because every other message has $P^\star(m) = \lambda_s\mu(m)$, the logarithm is negative for clipped commands, and $P(c) \le r(c)$. Commands with $r(c)=0$ carry no mass under any $P \in \mathcal{Q}$ and are left out. By convexity $F(P) \ge F(P^\star)$, with equality only at $P^\star$. For a general $f$-divergence $\sum_m \mu(m) f(P(m)/\mu(m))$ the same computation applies with a subgradient of $f$, which is nondecreasing, in place of the logarithm. This covers $\DKL(\mu \,\|\, P)$ and total variation.

For \eqref{eq:parity-bound}, the mutual information is the smallest mean divergence from a common reference, so
\begin{align*}
I(S; M^q) &= \min_R \mathbb{E}_S\big[\DKL(P_{M^q \mid S} \,\|\, R)\big] \\
&\le \mathbb{E}_S\big[\DKL(P_S^{\otimes q} \,\|\, \mu^{\otimes q})\big] \\
&= q\,\mathbb{E}_S\big[\DKL(P_S \,\|\, \mu)\big].
\end{align*}

For the update \eqref{eq:parity-update}, let $Q(c) = P(\widehat{Y}=c,\, C \ge \tau(c))$ be the release rates at thresholds $\tau$ and $Q(\perp) = 1 - \sum_c Q(c)$. The mean step of $\tau(c)$ is $\eta\,G_c$ with $G_c = \tfrac{\beta}{w_c}Q(c) - (1-\beta)Q(\perp)$. A threshold inside $(1/K, 1)$ is stationary when $G_c = 0$, that is $Q(c) = \lambda\mu(c)$ with $\lambda = Q(\perp)/\beta$. A threshold at the floor $1/K$ releases every prediction, $Q(c) = r(c)$, and stays there when $G_c \le 0$, that is $r(c) \le \lambda\mu(c)$. A threshold at $1$ releases nothing and has $G_c < 0$. So $Q(c) = \min\{r(c), \lambda\mu(c)\}$, and normalization gives $\lambda = \lambda_s$: the stationary message distribution is $P^\star_s$. Moreover $G = \nabla\Phi$ for the strictly convex function $\Phi(Q) = \tfrac12\sum_c \tfrac{\beta}{w_c}Q(c)^2 + \tfrac{1-\beta}{2}\big(\sum_c Q(c)\big)^2 - (1-\beta)\sum_c Q(c)$. If the confidence has a density given each predicted command, raising $\tau(c)$ lowers $Q(c)$ at a rate $a_c \ge 0$, so along the mean dynamics $\tfrac{d}{dt}\Phi = -\eta\sum_c a_c G_c^2 \le 0$, and the minimizer of $\Phi$ over $0 \le Q(c) \le r(c)$ is again $P^\star_s$. The update is thus a stochastic gradient method for a convex problem.
\end{IEEEproof}

\section{Supplementary tables}
\label{app:tables}

This appendix collects the complete protocol overview (Table~\ref{tab:protocol-map}), the adversarial-censoring audit on PhysioNet (Table~\ref{tab:audit-physionet}), the certified LDP accuracy grid across all privacy budgets (Table~\ref{tab:cert}), the full pre-specified confirmation table on the Stieger corpus (Table~\ref{tab:parity-analyses}), and the seven-test Holm-Bonferroni confirmatory family (Table~\ref{tab:tests}).

\begin{table*}[t]
\centering
\scriptsize
\caption{Overview of experimental protocols, data splits, attackers, independent units, and what each study establishes.}
\label{tab:protocol-map}
\begin{tabular}{>{\raggedright\arraybackslash}p{2.5cm}>{\raggedright\arraybackslash}p{3.2cm}>{\raggedright\arraybackslash}p{3.7cm}>{\raggedright\arraybackslash}p{2.2cm}>{\raggedright\arraybackslash}p{4.3cm}}
\toprule
Study & Dataset and source split & Release and attacker & Indep.\ unit & Supported conclusion \\
\midrule
Held-out AGTCNet and habit stress test (Sections~\ref{sec:res-heldout} and~\ref{sec:res-streams}) & PhysioNet 103 subj.\ (5 groups), all 15 official AGTCNet ckpts & Penultimate feature (5 attacks and LDA) vs.\ 1-bit command (run 0 enrol, runs 1 to 2 test) & 5 subject groups (3-ckpt mean) & Exposure drop for unseen decoder users; sequence and habit limits \\
Cross-ecosystem BCI IV-2a (Section~\ref{sec:res-heldout}) & Graz BCI IV-2a (9 subj., 2 separate-day sessions, 4 classes), EEGNet (5 seeds) & Native 64-D, 4-D posterior, 2-bit command (5 feature attacks and categorical MAP) & 5 seeds (2-session mean) & Separate-day four-class replication on a second acquisition ecosystem \\
Matched perturbations (Section~\ref{sec:res-matched}) & PhysioNet 109 subj., 3 leave-one-run-out folds, MengEEGNet (5 seeds) & Raw EEG, RAND, EMIN, EMAX, 1-bit command, per-command LDP & 5 seeds (3-run mean) & Joint utility and exposure across release contracts \\
Removal baselines and certified noise (Section~\ref{sec:res-audit}) & BCI IV-2a (9 subj., 2 session folds) and PhysioNet 109 subj.\ (3 run folds), MengEEGNet (5 seeds) & Published ID-RemovalNet results, adversarial censoring (own adversary, 5 new attackers, command), and noisy feature (Gaussian, Laplace) vs.\ randomized command & 5 seeds (fold mean) & Internal adversary underestimates attack success; command release composes monotonically and keeps higher accuracy under certified LDP \\
Command streams (Section~\ref{sec:res-streams}) & Seven held-out settings across PhysioNet, BCI IV-2a, and Stieger & Hard command over $q$ messages, with true cue as post hoc control & 5 groups or subjects & Command streams identify users via decoder error; true cues stay at chance \\
Abstention-Rate Equalization (Section~\ref{sec:res-selective}) & PhysioNet $K=2$ (103 subj.), PhysioNet $K=4$ (105 subj.\ CV and 50 subj., two decoders), and BCI IV-2a LOSO $K=4$ (9 subj.) & Hard ($K$) vs.\ Global vs.\ ARE gallery/online ($K+1$) under deterministic-tie and $q$-block attacks & 5 groups (grouped corpora) or subjects (post hoc) & Safety-privacy trade-off, KL decomposition, and causal equalization gain \\
Message-Distribution Equalization (Section~\ref{sec:res-parity}) & Initial five settings above and unseen Stieger corpus (62 subj., sessions 1 and 2, subject-grouped 5-fold EEGNet CV, 3 seeds) & ARE vs.\ MDE ($K+1$) under $q$-block attacks (enrolment on first pass or on deployed stream) and Markov attacker & 5 subject groups & Pre-specified confirmation that MDE lowers sequence identification within and across sessions while cutting FAR \\
Local CPU compute (Section~\ref{sec:res-compute}) & EEGNet (128 Hz and 160 Hz) and binary AGTCNet static accounting & Causal 4th-order Butterworth filter plus single-thread FP32 forward latency & 100-trial median & Sub-3 ms end-to-end local EEGNet execution inside trusted transmitter \\
\bottomrule
\end{tabular}
\end{table*}

\begin{table*}[t]
\centering
\scriptsize
\setlength{\tabcolsep}{5pt}
\caption{Adversarial censoring on the matched PhysioNet protocol (109 users, chance \audPnChance, five seeds, 95\% intervals), with the columns of Table~\ref{tab:audit}.}
\label{tab:audit-physionet}
\begin{tabular}{lcccc}
\toprule
 & & \multicolumn{3}{c}{User identification (\%)} \\
\cmidrule(lr){3-5}
Released feature & BCA (\%) & Network's own classifier & New attackers on the feature & Command of the same model \\
\midrule
\auditPnRows
\bottomrule
\end{tabular}
\end{table*}

\begin{table*}[t]
\centering
\footnotesize
\caption{Balanced accuracy (\%) of certified releases (five seeds). Feature releases are clipped, perturbed, and decoded by a receiver trained on the noisy release, where Gaussian noise follows the analytic Gaussian mechanism with $\delta = 10^{-5}$.}
\label{tab:cert}
\begin{tabular}{lllcccccc}
\toprule
Corpus & Release & Dimension & Guarantee & $\epsilon=1$ & $\epsilon=2$ & $\epsilon=4$ & $\epsilon=8$ & No noise \\
\midrule
\certRows
\bottomrule
\end{tabular}

\smallskip
\raggedright\footnotesize $^{\mathrm{a}}$Post hoc pure $\epsilon$-LDP baseline added after the pre-specified comparison.
\end{table*}

\begin{table*}[t]
\centering
\scriptsize
\caption{All analyses named in the protocol of the confirmation on the Stieger corpus ($\beta=0.20$). Differences are in percentage points with 95\% intervals, and the unit of each test is given.}
\label{tab:parity-analyses}
\begin{tabular}{llcrcr}
\toprule
 & & \multicolumn{2}{c}{Same session} & \multicolumn{2}{c}{Later session} \\
\cmidrule(lr){3-4}\cmidrule(lr){5-6}
Quantity & Unit & Difference & $p$ & Difference & $p$ \\
\midrule
\parityAnalysisRows
\bottomrule
\end{tabular}
\end{table*}

\begin{table*}[t]
\centering
\footnotesize
\caption{Complete confirmatory/exploratory inferential family (seven two-sided one-sample $t$-tests, $df=4$, exact sample standard deviation, Holm-Bonferroni correction across all seven rows).}
\label{tab:tests}
\begin{tabular}{llcccc}
\toprule
Comparison & Unit & Mean diff.\ (pts) & $t(4)$ & Raw $p$ & Holm $p$ \\
\midrule
\testRows
\bottomrule
\end{tabular}
\end{table*}

\end{document}